\documentclass[twocolumn]{aastex702}

\graphicspath{{./}{figures/}}
\usepackage{amsmath}
\usepackage{multirow}    
\usepackage{array}       
\usepackage{comment}
\usepackage{natbib}
\usepackage{graphicx}
\usepackage{epstopdf}
\usepackage{placeins}
\usepackage{siunitx}
\usepackage{longtable}
\usepackage{booktabs}
\DeclareUnicodeCharacter{FF1B}{;}
\hypersetup{hypertexnames=false}
\begin{document}
\title{No Evidence for Kick-Induced Spin in the Observed Pulsar Population}

\author[0000-0002-5755-7737]{Zheng Li}
\affiliation{Department of Physics, Faculty of Arts and Sciences, Beijing Normal University, Zhuhai 519087, China}
\affiliation{School of Physics and Astronomy, Beijing Normal University, Beijing 100875, China}
\email{l.z@bnu.edu.cn}

\author[0000-0002-3309-415X]{Zhi-Qiang You}
\affiliation{Institute for Gravitational Wave Astronomy, Henan Academy of Sciences, Zhengzhou 450046, Henan, China}
\email{you_zhiqiang@whu.edu.cn}

\author[0000-0002-2187-4087]{Xiaojin Liu}
\affiliation{Department of Physics, Faculty of Arts and Sciences, Beijing Normal University, Zhuhai 519087, China}
\email[show]{xliu@bnu.edu.cn}

\author[0000-0001-7049-6468]{Xing-Jiang Zhu}
\affiliation{Department of Physics, Faculty of Arts and Sciences, Beijing Normal University, Zhuhai 519087, China}
\affiliation{Institute for Frontiers in Astronomy and Astrophysics, Beijing Normal University, Beijing 102206, China}
\email[show]{zhuxj@bnu.edu.cn}

\begin{abstract}
Quantifying the physical relation between pulsar spin and natal kick is important for understanding asymmetries in core-collapse supernovae. We develop a stochastic natal-kick model in which the contributions to pulsar spin and velocity accumulate through multiple independent impulses rather than a single off-center kick. Using a Bayesian population-synthesis analysis, we model the joint distribution of observed periods and transverse velocities for 77 isolated pulsars with high-precision parallax measurements, together with a subsample of 47 young objects with characteristic ages $\tau_c \le$ 10 Myr. For both samples and all tested configurations, models with and without kick-induced spin yield nearly identical maximum likelihoods. Because including this contribution adds four parameters, the Bayesian information criterion favors the model without it. 
The data therefore do not require a kick-induced spin contribution, indicating no observational preference for a coupling between birth spin and natal-kick magnitude.
This result provides a reference for core-collapse supernova simulations investigating the role of natal kicks in setting neutron-star birth spins. 

\end{abstract}


\section{Introduction}\label{sec:1}
Neutron stars (NSs) are compact remnants commonly formed in core-collapse supernovae (CCSNe) \citep{baade1934remarks,2016PASA...33...48M}. During these cataclysmic events, newborn pulsars are typically endowed with high velocities, often referred to as ``natal kicks'',
commonly reaching several hundred \(\text{km s}^{-1}\), with an inferred
high-velocity tail extending to approximately
\(1000~\text{km s}^{-1}\) \citep{lyne1994high,arzoumanian2002velocity,2005MNRAS.360..974H,2017A&A...608A..57V,2020MNRAS.494.3663I,2025ApJ...989L...8D}, although a low-velocity tail is also present in the observed pulsar population. At the same time, the redistribution of angular momentum during collapse determines the birth spin period \citep{heger2000presupernova,ott2006spin,2012Ap&SS.341..457P,2022MNRAS.514.4606I,2024ApJ...968..105D}. 
Constraining the joint birth distributions of these kinematic and rotational properties is important for understanding supernova asymmetries, compact-binary formation, and the gravitational-wave signals from both compact-binary mergers and CCSNe \citep{belczynski2002comprehensive,abbott2016observation,tauris2017formation,2026PhRvD.113f3015D}.

A central question is whether natal kicks and birth spin are physically coupled. \citet{spruit1998birth} proposed that off-center impulses during the explosion can simultaneously generate linear and angular momentum, leading to a spin–velocity correlation. Subsequent analytical work showed that the degree of alignment depends on the kick timescale and on the amount of pre-existing spin in the proto-neutron star (PNS) \citep{2001ApJ...549.1111L,2007ApJ...656..399W}. Observationally, spin-axis and proper-motion alignments have been reported in several young pulsars \citep{2005MNRAS.364.1397J,2007ApJ...660.1357N,2013MNRAS.430.2281N}, and more recent work showed that spin-kick alignment, if ignored, can bias inference on the three-dimensional (3D) velocity distribution \citep{2023ApJ...944..153M,2026ApJ..1000..288L}.

Several physical mechanisms have been proposed for natal kicks and their possible coupling with spin. 
Hydrodynamic instabilities such as the standing accretion shock instability (SASI) can produce strong rotational flows near the PNS \citep{2007Natur.445...58B,2013ApJ...770...66H}. 
Neutrino-related mechanisms can also contribute to the kick and induce spin \citep{2022MNRAS.517.3938C}. 
Large-scale ejecta asymmetries can carry away net linear momentum, imparting a recoil to the neutron star through momentum conservation \citep{2008A&A...477..931S,2013A&A...552A.126W}. 
Asymmetric fallback can subsequently transfer angular momentum to the neutron star and modify its spin magnitude and orientation. 
If the fallback angular momentum is correlated with the ejecta asymmetry responsible for the recoil, it may introduce a spin--velocity correlation which depends on the flow geometry \citep{2022ApJ...926....9J,2023MNRAS.526.2880M}.

Reconstructing the intrinsic birth distributions from observed pulsar samples is non-trivial. 
Pulsar spin periods evolve over time through magnetic-dipole spin-down, which can obscure the birth distribution \citep{2012Ap&SS.341..457P,2022MNRAS.514.4606I}. 
Observed velocities are also affected by distance uncertainties and projection effects, so the comparison should be made in observable space whenever possible \citep{2005MNRAS.360..974H,2025A&A...700A..75D}. 
High-precision parallax-based distance catalogs are therefore important for reducing systematic uncertainty in transverse velocities \citep{2019ApJ...875..100D}. 

In this work, we follow the Bayesian population-synthesis approach used in previous astrophysical inference studies \citep{2010PhRvD..81h4029M,2022PhR...955....1M}. 
To preserve possible correlations between spin period and transverse velocity in the joint ($P$,$V_{\rm trans}$) space, we construct the likelihood using multivariate kernel density estimation (KDE), whose statistical basis is well established \citep{2015mdet.book.....S,2018MNRAS.481.4009V}. 
Motivated by the earlier kick-induced-spin study of \citet{2011ApJ...742...81F} and the single-kick framework of \citet{2023ApJ...958..130F}, we extend the model to a stochastic-kick picture in which the intrinsic natal velocity and birth spin arise from multiple independent impulses. 
We test whether the resulting kick-induced spin can be identified in the observable $P$--$V_{\rm trans}$ space by comparing this model with a null model without kick-induced spin, and we interpret the effective kick radius as a population-level effective root-mean-square (RMS)
off-center kick radius, rather than as the offset of any individual impulse.

The paper is organized as follows. 
Section~\ref{sec:2} describes our pulsar sample and Section~\ref{sec:3} introduces the stochastic natal-kick model that connects the transverse-velocity and birth-spin distributions through an effective off-center kick 
radius $R_{\rm eff}^{\rm kick}$. 
Section~\ref{sec:4} details the Bayesian inference framework based on a 
multivariate KDE likelihood in the $P$--$V_{\rm trans}$ plane, while Section~\ref{sec:5} presents the posterior constraints on the model parameters and the comparison with the null model. 
Section~\ref{sec:6} discusses their physical implications, and Section~\ref{sec:conclusions} summarizes our conclusions.

\section{Sample Selection}\label{sec:2}

Our sample is compiled from two distinct data sources: the ATNF Pulsar Catalogue\footnote{\label{fn:2}\url{https://www.atnf.csiro.au/research/pulsar/psrcat/}} \citep{2005AJ....129.1993M} and the Cornell pulsar-parallax compilation\footnote{\label{fn:1}\url{https://hosting.astro.cornell.edu/research/parallax/}}. 
Rotational periods ($P$) are taken from the former, while parallax measurements ($\varpi$) are taken from the latter.
To ensure robust distance estimates, we implement a quality threshold of $\varpi/\sigma_{\varpi} \ge 3$ \citep{2025A&A...704A.308D}. 
This criterion reduces non-linear biases (e.g., the Lutz-Kelker bias) in the derivation of transverse velocities from parallax measurements. 
The heliocentric transverse velocity is given by \citep{2020MNRAS.494.3663I}
\begin{equation}
V_{\rm trans}=4.74 \,\frac{\mu_{\rm tot}}{\varpi}\ {\rm km\,s^{-1}},
\label{eq1}
\end{equation} 

where $\mu_{\rm tot}=(\mu_{\alpha}^{2}+\mu_{\delta}^{2})^{1/2}$ is the total proper motion in units of mas yr$^{-1}$ and $\varpi$ is the parallax in units of milliarcseconds. 
Throughout this work, \(V_{\rm trans}\) and \(V_\perp\) are used interchangeably to denote transverse speed.
For the likelihood analysis, we further remove the contributions from the Solar peculiar motion and Galactic differential rotation. The resulting transverse peculiar velocity relative to the local standard of rest (LSR), $V_{\perp,\mathrm{pec}}^{\mathrm{LSR}}$, is the velocity quantity used in the statistical analysis.
The transformation and uncertainty estimate are described in Appendix~\ref{app:lsr}.

To isolate the natal birth properties, we further restrict the sample to pulsars with $P>$ 0.1 s.
This cut effectively excludes the recycled population, whose spin periods have been modified by binary accretion processes and no longer reflect their birth states. 
We also remove pulsars in binary systems, globular clusters, and anomalous X-ray pulsars \citep{2023ApJ...958..130F}.
In the end, our dataset consists of 77 pulsars (see Table \ref{taba1}). 
To test for potential biases introduced by long-term secular spin-down and Galactic orbital evolution \citep{2024A&A...687A.272D}, we evaluate both this full sample and a young subsample of 47 pulsars with a characteristic age $\tau_{c}\le$10 Myr, which are less affected by spin-down and remain closer to their birth states.

\section{Theoretical model}\label{sec:3}

\subsection{Stochastic Kick Model and Velocity Distribution}

In this section, we construct a population-level stochastic-kick model that links the natal-kick velocity distribution to the birth-period distribution of radio pulsars. 
We extend the single-off-center-kick framework proposed by \citet{2023ApJ...958..130F} to a stochastic-kick picture, where the natal kinematic and rotational properties arise from the cumulative effect of multiple independent impulses rather than a single event. 
The model is not intended to reconstruct the kick history of individual pulsars. 
Instead, it provides an effective RMS relation between the velocity of the synthetic pulsar population and the spin scale of the corresponding birth-period distribution. 

For a sample with $N_{\rm psr}$ pulsars, denote the mass and moment of inertia of the $i$-th pulsar by $M_i$ and $I_i$, respectively, and assume the pulsar experienced $N_{i}$ independent and random small impulses at birth. 
Then the resulting three-dimensional kick velocity is $\mathbf{V}_{i}=\frac{1}{M_{i}} \sum^{N_{i}}_{j=1}\Delta \mathbf{p}_{ij}$, where $\Delta \mathbf{p}_{ij}$ is the momentum of the $j$-th impulse and $\Delta p_{ij}\equiv|\Delta\mathbf{p}_{ij}|$ is the magnitude. The square of the velocity is then
\begin{equation}
V_{i}^{2}=\frac{1}{M_{i}^{2}} \left [\sum^{N_{i}}_{j=1}|\Delta \mathbf{p}_{ij}|^{2}+2\sum_{j=1}^{N_{i}-1}\sum_{k=j+1}^{N_{i}} (\Delta \mathbf{p}_{ij} \cdot \Delta \mathbf{p}_{ik})\right].
\label{eq2}
\end{equation}
For each pulsar, if its impulse directions are mutually independent and isotropically distributed conditional on its mass \(M_i\), number of impulses \(N_i\), and impulse magnitudes, the cross terms in Equation (\ref{eq2}) vanish upon averaging over directions. The second moment of the pulsar population's kick-velocity is then
\begin{equation}
\langle V^2\rangle
=
\left\langle \frac{1}{M^2}
\sum_{j=1}^{N}|\Delta\mathbf{p}_{j}|^2\right\rangle .
\label{eq:3}
\end{equation}
Here, angle brackets denote ensemble averages over the pulsar population; \(M\), \(N\), and \(\Delta\mathbf p_j\) denote the corresponding quantities for a randomly selected pulsar, with the pulsar index suppressed. The cross terms need not vanish for an individual pulsar, which can therefore acquire a nonzero recoil velocity. At the population level, isotropy gives a vanishing mean velocity vector, \(\langle\mathbf V\rangle_{\rm pop}=\mathbf 0\), while the mean squared velocity remains positive, \(\langle V^2\rangle_{\rm pop}>0\). Appendix~\ref{app:crossterm} derives Equation~(\ref{eq:3}) and gives the corresponding finite-sample expression. Impulses with correlated directions, such as pairs that cancel exactly, lie outside this independence assumption; their effect is discussed below Equation~(\ref{eq7}) and in Appendix~\ref{app:crossterm}.

To obtain the factorized population-level RMS velocity relation used below, we further assume that $M_i$ and $N_i$ are statistically independent and that each impulse magnitude has the common conditional second moment $\mathbb E[\Delta p_{ij}^2\mid M_i,N_i]=\langle\Delta p^2\rangle$. 
This is an idealized assumption of the stochastic model rather than a statement about the detailed supernova dynamics; possible correlations are discussed in Section~\ref{sec:6.4}.
Under these assumptions, Wald's identity \citep{wald2004sequential} gives
\begin{equation}
\langle V^{2}\rangle=\langle\frac{1}{M^{2}}\rangle \langle N\rangle \langle\Delta p^{2}\rangle.
\label{eq:4}
\end{equation}
The averages over the pulsar population are $\langle M^{-2}\rangle$ and $\langle N\rangle$, whereas $\langle\Delta p^2\rangle$ is the mean squared magnitude over the impulse-event ensemble.
The corresponding sample means are $\overline{M^{-2}}=N_{\rm psr}^{-1}\sum_i M_i^{-2}$, $\overline{N}=N_{\rm psr}^{-1}\sum_iN_i$, and $\overline{\Delta p^2}=(\sum_i\sum_j|\Delta\mathbf p_{ij}|^2)/(\sum_iN_i)$.

For comparison with the astrometric data, we define the transverse velocity of the \(i\)-th pulsar as $V_{{\rm trans},i}=V_i\sin\beta_i$, where \(\beta_i\) is the angle between the three-dimensional velocity vector and the line of sight. If the velocity magnitude and orientation are statistically independent, the population second moment is
\begin{equation}
\langle V_{\rm trans}^2\rangle
=
\langle V^2\rangle
\langle \sin^2\beta\rangle .
\label{eq:5}
\end{equation}

\subsection{Angular Velocity and the Initial Period Distribution}

Although the same impulses generate both the recoil and the kick-induced angular momentum, their net magnitudes need not be proportional for an individual neutron star because the angular-momentum contribution also depends on the impulse offset and geometry. To derive the kick-induced angular velocity, we first decompose the angular momentum generated by the individual off-center impulses into diagonal and cross contributions. For the $i$-th neutron star, the kick-induced angular momentum is
\(\mathbf{J}_{i}=\sum_{j=1}^{N_{i}}
(\mathbf{R}_{ij}\times\Delta\mathbf{p}_{ij})\), with squared magnitude
\begin{equation}
J_i^2=
\sum_{j=1}^{N_i}|\mathbf R_{ij}\times\Delta\mathbf p_{ij}|^2
+\sum_{j\ne k}(\mathbf R_{ij}\times\Delta\mathbf p_{ij})
\cdot(\mathbf R_{ik}\times\Delta\mathbf p_{ik}).
\label{eq:6}
\end{equation}
For each impulse, $\left|\mathbf{R}_{ij}\times\Delta\mathbf{p}_{ij}\right|^{2}
=R_{ij}^{2}\Delta p_{ij}^{2}\sin^{2}\alpha_{ij}$,
where $R_{ij}\equiv|\mathbf{R}_{ij}|$ is the magnitude of the offset vector from the stellar center to the location of the $j$-th impulse, and $\alpha_{ij}$ is the angle between $\mathbf{R}_{ij}$ and $\Delta\mathbf{p}_{ij}$. 
In Equation~(\ref{eq:6}), the first sum represents the $j=k$ (diagonal) contribution, denoted by $D_i$, while the second represents the
$j\neq k$ (cross) contribution, denoted by $X_i$. The diagonal term is non-negative ($D_i\geq0$), whereas \(X_i\) can be positive or negative. Accordingly, $X_i$ quantifies the extent to which the individual torque contributions reinforce or cancel one another. As an illustrative limiting case, two equal, parallel impulses acting at opposite offsets produce a nonzero net recoil while their torque contributions cancel.

For $\langle D\rangle>0$, we introduce a dimensionless torque-coupling factor $\zeta_J$, defined by
\begin{equation}
\zeta_J^2\equiv \frac{\langle D+X\rangle}{\langle D\rangle}
=1+\frac{\langle X\rangle}{\langle D\rangle}.
\label{eq:zeta}
\end{equation}
The diagonal-only RMS approximation corresponds to $\zeta_J=1$ and $\langle X\rangle=0$. Values $0<\zeta_J<1$ describe net cancellation, while $\zeta_J>1$ describes net reinforcement of the torque contributions. Complete cancellation gives $\zeta_J=0$. Negative values do not describe a separate case, because $\langle D+X\rangle=\langle J^2\rangle\geq0$ and $\zeta_J$ is defined as the non-negative root of Equation~(\ref{eq:zeta}). 
Applying the Cauchy--Schwarz inequality to the sum of impulse torques in Equation~(\ref{eq:6}) gives $J_i^2 \le N_i D_i$. For a fixed impulse count $N$ across pulsars, taking the population average yields $\zeta_J \le \sqrt{N}$, with equality when all $N$ impulse torques have equal magnitude and identical direction. 
The $[0,1]$ prior used in the main analysis restricts the model to cancellation and the diagonal-only baseline. We test wider priors that allow reinforcement in Section~\ref{sec:sensitivity}.

The kick-induced angular velocity of the $i$-th neutron star is related to its angular momentum by $\Delta\boldsymbol{\Omega}_i=\mathbf{J}_i/I_i$.
Assuming that \(I_i\) is statistically independent of the torque contributions, the population second moment of the kick-induced angular velocity can be written as

\begin{equation}
\langle\Delta\Omega^2\rangle
=
\zeta_J^2 \left \langle I^{-2}\right \rangle \left\langle
\sum_{j=1}^{N}R_{j}^2\Delta p_{j}^2\sin^2\alpha_{j}
\right\rangle .
\label{eq8}
\end{equation}

To obtain the factorized population-level relation below, we further assume that \(N_i\) is statistically independent of the impulse-event properties and that the average of $R_{ij}^{2}\Delta p_{ij}^{2}\sin^{2}\alpha_{ij}$ factorizes into the
product of the corresponding averages. Applying Wald's identity to the sum over impulse events then gives
\begin{equation}
\langle \Delta\Omega^2\rangle
=
\zeta_J^{2}\left\langle I^{-2}\right\rangle
\left\langle N\right\rangle
\left\langle R^2\right\rangle
\left\langle \Delta p^2\right\rangle
\left\langle \sin^2\alpha\right\rangle .
\label{eq:8}
\end{equation}

As in Equation~(\ref{eq:4}), $\langle R^2\rangle$, $\langle\Delta p^2\rangle$, and $\langle\sin^2\alpha\rangle$ in Equation~(\ref{eq:8}) are averages over impulse events, whereas $\langle I^{-2}\rangle$ and $\langle N\rangle$ are averages over pulsars.
To express these averages in terms of the effective quantities used in the subsequent spin--velocity relation, we define
$R_{\rm eff}^{\rm kick}\equiv \langle R^2\rangle^{1/2}$,
$\sin\alpha_{\rm eff}\equiv \langle \sin^2\alpha\rangle^{1/2}$, $I_{\rm eff}\equiv \langle I^{-2}\rangle^{-1/2}$, $M_{\rm eff}\equiv \langle M^{-2}\rangle^{-1/2}$ and $\sin\beta_{\rm eff}\equiv \langle \sin^2\beta\rangle^{1/2}$.
In particular, $R_{\rm eff}^{\rm kick}$ represents a population-level effective RMS off-center kick radius.
Combining Equations~(\ref{eq:4}), (\ref{eq:5}), and (\ref{eq:8}) gives the RMS kick-induced angular velocity:

\begin{equation}
    \Delta \Omega_{\rm rms} = \zeta_J \cdot \frac{M_{\rm eff}}{I_{\rm eff}} \cdot \frac{R_{\rm eff}^{\rm kick} \cdot \sin\alpha_{\rm eff} \cdot \langle V_{\rm trans}^{2}\rangle^{1/2}} {\sin\beta_{\rm eff}}.
    \label{eq7}
\end{equation}

Equation~(\ref{eq7}) has the same algebraic form as Equation~(5) of \citet{2023ApJ...958..130F}, apart from the factor $\zeta_J$, but the two relations describe different physical pictures. Their relation ties the kick-induced spin of an individual pulsar to its own transverse velocity through a single
off-center kick, whereas ours relates population RMS quantities for
multiple stochastic impulses, with $M_{\rm eff}$, $I_{\rm eff}$,
$\sin\alpha_{\rm eff}$, $\sin\beta_{\rm eff}$, and
$R_{\rm eff}^{\rm kick}$ interpreted as effective population quantities.

Equation~(\ref{eq7}) also inherits the assumption of independent, isotropic impulse directions used to derive Equations~(\ref{eq:3}) and~(\ref{eq:4}). If the impulse directions of a pulsar were correlated such that the cross terms made a nonzero net contribution, with the remaining moment and projection factorizations in Equations~(\ref{eq:4}), (\ref{eq:5}), and~(\ref{eq:8}) retained, the right-hand side of Equation~(\ref{eq:4}) would acquire a factor $\zeta_V^2$ analogous to $\zeta_J^2$ (Appendix~\ref{app:crossterm}). For $\zeta_V>0$, Equation~(\ref{eq7}) would contain the ratio $\zeta_J/\zeta_V$. In the present analysis, we adopt independent, isotropic impulse directions, for which $\zeta_V=1$, and therefore do not introduce $\zeta_V$ as a separate parameter.

The effective projection factor $\sin\beta_{\rm eff}$ and the model-predicted transverse-velocity RMS determine how the natal-velocity distribution enters Equation~(\ref{eq7}). 
Although synthetic natal velocities are projected isotropically, $\sin\beta_{\rm eff}$ is retained as a phenomenological population-level factor that allows the RMS projection relation to depart from its ideal isotropic expectation.
In the Bayesian population-synthesis implementation described in Section~\ref{sec:4}, $\langle V_{\rm trans}^{2}\rangle^{1/2}$ is computed from the model-predicted transverse-velocity population for each parameter vector $\theta$. 
Thus, the natal-velocity distribution enters the spin model through its predicted transverse-velocity RMS rather than through a fixed value measured from the observed sample.

To connect the kick-induced angular-velocity to the birth-period distribution through the spin relation $P_{0}=2\pi/\Omega_{0}$,
 we denote the total birth
angular velocity vector of the $i$-th neutron star by
$\boldsymbol{\Omega}_{0,i}$, the angular velocity inherited from
the progenitor core by $\boldsymbol{\Omega}_{b,*,i}$, and the kick-induced
angular-velocity contribution by $\Delta\boldsymbol{\Omega}_{i}$.
Thus,
$\Omega_{0,i}^{2}=\Omega_{b,*,i}^{2}+\Delta \Omega_{i}^{2} +2 \Omega_{b,*,i}\Delta \Omega_{i} \cos\gamma_{i}$, where $\gamma_{i}$ is the angle between $\boldsymbol{\Omega}_{b,*,i}$ and $\Delta\boldsymbol{\Omega}_{i}$. 
Assuming that $\gamma_{i}$ is isotropically distributed and independent of the two angular-velocity magnitudes, the cross term vanishes in the ensemble average, giving

\begin{equation}
    \langle \Omega_{0}^{2}\rangle= \langle \Omega_{b,*}^{2}\rangle +\Delta \Omega_{\rm rms}^{2}.
    \label{eq:omega0}
\end{equation}

We distinguish three period quantities that connect the progenitor-inherited spin to the present-day observed spin.
The progenitor-inherited spin component is characterized by the progenitor-spin period $(P_{b,*}\equiv2\pi/\langle\Omega_{b,*}^{2}\rangle^{1/2})$. Under approximate conservation of the progenitor core's angular momentum during collapse, contraction of the progenitor core increases its spin rate and shortens this period; we therefore give an order-of-magnitude estimate of $P_{b,*}$ in Section~\ref{sec:progenitor}. 
By contrast, $P_0$ denotes the neutron-star birth period after the kick-induced angular-momentum contribution has been included.
The present-day observed period $P_{\rm obs}$ generally differs from the neutron-star birth period $P_0$ because of spin-down evolution. Following \cite{2023ApJ...958..130F}, we account for magnetic-dipole spin-down through the dimensionless age parameter $\tilde{\tau}\equiv \tau/\tau_{\rm c}$, where $\tau$ is the true age and $\tau_{\rm c}=P_{\rm obs}/(2\dot{P}_{\rm obs})$ is the characteristic age. The observed period is then related to the birth period by $P_{\rm obs}=P_{0}/\sqrt{1-\tilde{\tau}}$, such that $\langle P_{\rm obs}^{2}\rangle=\langle P_{0}^{2}\rangle \langle \frac{1}{1-\tilde{\tau}}\rangle$. 

At the population level, we characterize the birth spin and birth period through their RMS quantities. 
Consistent with the stochastic kick model of \citet{spruit1998birth}, the birth spin distribution is characterized by the RMS angular velocity
$\Omega_{0,\rm rms}\equiv \langle \Omega_{0}^{2}\rangle^{1/2}$.
We define the RMS birth period as $P_{0,\rm rms}\equiv \langle P_{0}^{2}\rangle^{1/2}\simeq 2\pi/\Omega_{0,\rm rms}$.
Spin evolution then maps the RMS birth period to the RMS observed period through
\begin{equation}
P_{\rm obs,rms}
=
P_{0,\rm rms}
\left\langle \frac{1}{1-\tilde{\tau}}\right\rangle^{1/2}.
\end{equation}

To construct the individual birth-period distribution from $P_{0,\rm rms}$, we assume that the birth periods follow a Weibull distribution \citep{2024ApJ...962...80L,2024ApJ...968..105D}, $P_0\sim {\rm Weibull}(k_w,\lambda)$, where \(k_w\) is the shape parameter and \(\lambda\) is the scale parameter. For this distribution
\begin{equation}
\langle P_0^2\rangle^{1/2}
=
\lambda
\left[
\Gamma\left(1+\frac{2}{k_w}\right)
\right]^{1/2},
\end{equation}
which gives
\begin{equation}
\lambda
=
\frac{P_{0,\rm rms}}
{
\left[
\Gamma\left(1+\frac{2}{k_w}\right)
\right]^{1/2}
}.
\end{equation}

\section{Bayesian inference}\label{sec:4}
\subsection{KDE of the Model-predicted Joint Probability Density Function}

We infer the model parameters using Bayesian forward modeling of the joint spin-period--transverse-velocity distribution. 
For each parameter vector $\theta$, we generate a synthetic pulsar population by drawing natal velocities, isotropically projecting them into transverse velocities, computing the corresponding RMS kick-induced angular-momentum contribution from Equation (\ref{eq7}), drawing birth periods from the Weibull distribution independently of the individual velocities, and applying the phenomenological spin-evolution factor. The resulting synthetic population is then compared with the observed sample in the two-dimensional observable space of spin period and transverse velocity. 

To evaluate the likelihood, we define the parameter vector
$\theta=\{\phi_v,\allowbreak
R_{\rm eff}^{\rm kick},\allowbreak
\zeta_J,\allowbreak
\sin\alpha_{\rm eff},\allowbreak
\sin\beta_{\rm eff},\allowbreak
P_{b,*},\allowbreak
k_w,\allowbreak
f_{\rm evo},\allowbreak
M_{\rm eff},\allowbreak
I_{\rm eff}\}$.
Here, $\phi_v$ denotes the natal-velocity distribution parameters,
represented by $(V_1,V_2)$ for the Log-normal and Gamma models and by
$V_1$ for the Maxwellian model, while $f_{\rm evo}\equiv
\langle 1/(1-\tilde{\tau})\rangle^{1/2}$ is the spin-evolution factor.
In the marginalized configurations, $M_{\rm eff}$ and $I_{\rm eff}$ are
additionally included in $\theta$.
For a given $\theta$, we estimate the model-predicted joint probability
density function (PDF) in the two-dimensional observable space
\begin{equation}
\mathbf{x} = [\log_{10}(P/{\rm s}), \log_{10}(V_{\rm trans}/{\rm km~s^{-1}})]^{\rm T}.
\end{equation}
Here, the superscript ${\rm T}$ denotes the transpose.
The forward population-synthesis model then generates a synthetic sample
$S(\theta)=\{\mathbf{x}_j\}_{j=1}^{N_{\rm sim}}$, where $N_{\rm sim}$ is the number of simulated pulsars.
Because the model-predicted joint PDF $p(\mathbf{x}|\theta)$,
representing the probability density of $\mathbf{x}$ conditional on $\theta$,
is not available in closed form, we estimate it non-parametrically using a
multivariate kernel density estimator,
\begin{equation}
p(\mathbf{x}|\theta) \simeq \frac{1}{N_{\rm sim}}
\sum_{j=1}^{N_{\rm sim}} K_{\mathbf{H}}(\mathbf{x}-\mathbf{x}_j),
\end{equation}
where $K_{\mathbf{H}}$ is a multivariate normal kernel with bandwidth matrix $\mathbf{H}$:
\begin{equation}
K_{\mathbf{H}}(\mathbf{u}) = \frac{1}{2\pi \sqrt{|\mathbf{H}|}} \exp \left( -\frac{1}{2} \mathbf{u}^\mathsf{T} \mathbf{H}^{-1} \mathbf{u} \right).
\end{equation}
The resulting KDE provides a smooth numerical representation of the model-predicted probability density in the logarithmic observable plane, $(\log_{10}P,\log_{10}V_{\rm trans})$, and is used directly in the likelihood evaluation below.

\subsection{Bandwidth Matrix and Covariance}
Following Scott's Rule \citep{1992mde..book.....S}, we compute the
bandwidth matrix $\mathbf{H}$ by scaling the sample covariance matrix
$\mathbf{C}$ of the simulated data:
\begin{equation}
\mathbf{H}=N_{\rm sim}^{-1/3}\mathbf{C}.
\end{equation}
The sample covariance matrix $\mathbf{C}$ is
\begingroup\small\setlength{\arraycolsep}{1pt}
\begin{equation}
\mathbf{C}
=
\begin{pmatrix}
\sigma_{\log_{10} P}^{2}
&
\operatorname{cov}(\log_{10} P,\log_{10} V_{\rm trans})
\\
\operatorname{cov}(\log_{10} V_{\rm trans},\log_{10} P)
&
\sigma_{\log_{10} V_{\rm trans}}^{2}
\end{pmatrix},
\end{equation}
\endgroup
where $\operatorname{cov}(X,Y)$ denotes the sample covariance between
$X$ and $Y$.
This formulation ensures that the kernel adapts to the principal components of the simulated distribution, thereby preventing over-smoothing or the loss of structural features (e.g., the $P-V_{\rm trans}$ correlation).

\subsection{Marginalization of Observational Uncertainties}

For each observed pulsar $i$, we marginalize the likelihood over the uncertainty in transverse velocity, while treating the spin-period uncertainty as negligible. 
We use the Monte Carlo samples of the LSR-corrected transverse peculiar velocity described in Appendix~\ref{app:lsr}, and transform them into $\log_{10}V_{\rm trans}$ for likelihood evaluation. Denoting the observed data by $\mathbf{d}_i$, the likelihood contribution of pulsar $i$ is

\begin{equation}
\mathcal{L}_i(\theta) \simeq \int p(\mathbf{x} | \theta) p_{\text{obs}}(\mathbf{x} | \mathbf{d}_i) d\mathbf{x}.
\end{equation}
We evaluate this integral by Monte Carlo averaging over the $M_{\rm obs}$ observational realizations $\tilde{\mathbf{x}}_{i,m}$ of each pulsar:
\begin{equation}
\mathcal{L}_i(\theta) \approx \frac{1}{M_{\rm obs}} \sum_{m=1}^{M_{\rm obs}} p(\tilde{\mathbf{x}}_{i,m} | \theta).
\end{equation}

\subsection{Total Log-Likelihood and Numerical Implementation}

Assuming that the $N_{\text{obs}}$ pulsars are statistically independent, we obtain the total log-likelihood by summing the individual contributions derived above
\begin{equation}
\ln \mathcal{L}(\theta) = \sum_{i=1}^{N_{\text{obs}}} \ln \left[ \frac{1}{M_{\rm obs} \cdot N_{\text{sim}}} \sum_{m=1}^{M_{\rm obs}} \sum_{j=1}^{N_{\text{sim}}} \mathcal{N}(\tilde{\mathbf{x}}_{i,m} | \mathbf{x}_j, \mathbf{H}) \right].
\end{equation}

This expression is a Monte Carlo approximation to the population likelihood, since the model PDF is estimated from a finite synthetic population. 
The logarithmic summation is evaluated using the \texttt{logsumexp} operator to improve numerical stability. 
The posterior distribution is then obtained by combining the likelihood with the prior $\pi(\theta)$:

\begin{equation}
p(\theta | \{ \mathbf{d}_i \}) \propto \pi(\theta) \exp(\ln \mathcal{L}(\theta)).
\end{equation}

\subsection{Prior Distributions and Model Configurations}\label{sec:4.5}
To assess the robustness of our inference, we consider 12 model configurations. These configurations combine three different 3D natal-velocity distributions (Log-normal, Maxwellian, and Gamma), two treatments of the neutron star structural parameters (fixed vs. marginalized), and two sample selections (full sample vs. $\tau_c\le10$ Myr).

\begin{table*}[!t]
\caption{MCMC posterior medians and 1$\sigma$ credible intervals for the Full and Null spin models in each of the 12 configurations. The last column gives the maximum sampled log-likelihood, $\ln\mathcal{L}_{\max}$, from the separate \texttt{dynesty} nested-sampling runs described in section~\ref{sec:4.5}. The velocity parameters $(V_1,V_2)$ are $(\mu_{\text{kick}},\sigma_{\text{kick}})$ for the Log-normal model, $(k_{\text{kick}},\theta_{\text{kick}})$ for the Gamma model, and $(\sigma_{\rm M},\text{---})$ for the Maxwellian model.}
\label{tab:posterior_results}
\centering
\setlength{\tabcolsep}{2.6pt}
\renewcommand{\arraystretch}{1.22}
\footnotesize
\noindent\resizebox{\linewidth}{!}{%
\breaktabtrue 
\begin{tabular}{@{}lc*{12}{c}@{}}
\hline\hline
\multirow{2}{*}{Velocity model} & \multirow{2}{*}{Spin model} & $R_{\text{eff}}^{\text{kick}}$ & $\zeta_J$ & $\sin\alpha_{\rm eff}$ & $\sin\beta_{\rm eff}$ & $P_{b,*}$ & $k_w$ & $f_{\text{evo}}$ & $M_{\text{NS}}$ & $I_{45}$ & $V_1$ & $V_2$ & $\ln\mathcal{L}_{\max}$ \\
 & & (km) & & & & (ms) & & & ($M_{\odot}$) & & (param 1) & (param 2) & \\
\hline
\multicolumn{14}{c}{Young Subsample ($N=47$, $\tau_c \le 10$ Myr)} \\
\hline
\multirow{2}{*}{LN (Fixed $M,I$)} & Full & $9.22_{-3.78}^{+3.86}$ & $0.38_{-0.26}^{+0.37}$ & $0.37_{-0.24}^{+0.35}$ & $0.62_{-0.30}^{+0.26}$ & $427_{-219}^{+362}$ & $0.79_{-0.15}^{+0.15}$ & $6.60_{-2.93}^{+4.16}$ & --- & --- & $5.81_{-0.11}^{+0.10}$ & $0.54_{-0.08}^{+0.10}$ & $-37.748$ \\
 & Null & --- & --- & --- & --- & $346_{-167}^{+307}$ & $0.78_{-0.15}^{+0.15}$ & $4.19_{-2.03}^{+3.70}$ & --- & --- & $5.81_{-0.11}^{+0.10}$ & $0.54_{-0.08}^{+0.10}$ & $-37.754$ \\
\hline
\multirow{2}{*}{LN (Marg. $M,I$)} & Full & $9.39_{-4.06}^{+4.02}$ & $0.40_{-0.30}^{+0.38}$ & $0.43_{-0.28}^{+0.34}$ & $0.58_{-0.29}^{+0.28}$ & $448_{-211}^{+377}$ & $0.79_{-0.14}^{+0.14}$ & $5.91_{-2.51}^{+3.19}$ & $1.47_{-0.47}^{+0.66}$ & $1.54_{-0.66}^{+0.85}$ & $5.81_{-0.11}^{+0.10}$ & $0.54_{-0.08}^{+0.10}$ & $-37.733$ \\
 & Null & --- & --- & --- & --- & $340_{-155}^{+292}$ & $0.78_{-0.15}^{+0.15}$ & $4.30_{-2.09}^{+3.27}$ & $1.58_{-0.55}^{+0.62}$ & $1.28_{-0.54}^{+0.85}$ & $5.81_{-0.10}^{+0.10}$ & $0.54_{-0.08}^{+0.10}$ & $-37.733$ \\
\hline
\multirow{2}{*}{GA (Fixed $M,I$)} & Full & $9.34_{-4.12}^{+4.14}$ & $0.40_{-0.28}^{+0.38}$ & $0.38_{-0.25}^{+0.34}$ & $0.60_{-0.30}^{+0.27}$ & $471_{-251}^{+374}$ & $0.79_{-0.15}^{+0.15}$ & $6.79_{-3.07}^{+3.57}$ & --- & --- & $3.35_{-0.82}^{+1.05}$ & $114_{-29}^{+42}$ & $-37.934$ \\
 & Null & --- & --- & --- & --- & $347_{-160}^{+282}$ & $0.78_{-0.15}^{+0.15}$ & $4.20_{-1.94}^{+3.41}$ & --- & --- & $3.42_{-0.86}^{+1.15}$ & $112_{-30}^{+42}$ & $-37.940$ \\
\hline
\multirow{2}{*}{GA (Marg. $M,I$)} & Full & $10.06_{-4.48}^{+3.99}$ & $0.40_{-0.29}^{+0.37}$ & $0.42_{-0.27}^{+0.34}$ & $0.58_{-0.30}^{+0.27}$ & $455_{-246}^{+368}$ & $0.79_{-0.15}^{+0.15}$ & $6.68_{-3.14}^{+3.69}$ & $1.44_{-0.45}^{+0.67}$ & $1.41_{-0.61}^{+0.88}$ & $3.27_{-0.82}^{+1.04}$ & $117_{-30}^{+45}$ & $-37.916$ \\
 & Null & --- & --- & --- & --- & $331_{-157}^{+318}$ & $0.78_{-0.15}^{+0.15}$ & $4.44_{-2.24}^{+3.85}$ & $1.65_{-0.58}^{+0.59}$ & $1.41_{-0.62}^{+0.83}$ & $3.37_{-0.82}^{+1.10}$ & $114_{-30}^{+41}$ & $-37.929$ \\
\hline
\multirow{2}{*}{MA (Fixed $M,I$)} & Full & $9.51_{-4.63}^{+4.23}$ & $0.39_{-0.28}^{+0.38}$ & $0.37_{-0.24}^{+0.36}$ & $0.62_{-0.31}^{+0.27}$ & $467_{-256}^{+374}$ & $0.78_{-0.15}^{+0.15}$ & $6.63_{-3.20}^{+3.80}$ & --- & --- & $242_{-20}^{+22}$ & --- & $-38.846$ \\
 & Null & --- & --- & --- & --- & $337_{-153}^{+323}$ & $0.77_{-0.15}^{+0.15}$ & $4.30_{-2.13}^{+3.31}$ & --- & --- & $243_{-20}^{+22}$ & --- & $-38.856$ \\
\hline
\multirow{2}{*}{MA (Marg. $M,I$)} & Full & $9.14_{-4.02}^{+3.80}$ & $0.41_{-0.28}^{+0.38}$ & $0.43_{-0.28}^{+0.34}$ & $0.62_{-0.33}^{+0.26}$ & $438_{-209}^{+351}$ & $0.78_{-0.15}^{+0.15}$ & $6.06_{-2.51}^{+3.64}$ & $1.50_{-0.49}^{+0.62}$ & $1.38_{-0.61}^{+0.86}$ & $243_{-19}^{+22}$ & --- & $-38.849$ \\
 & Null & --- & --- & --- & --- & $373_{-179}^{+330}$ & $0.77_{-0.15}^{+0.15}$ & $3.89_{-1.88}^{+3.46}$ & $1.62_{-0.56}^{+0.60}$ & $1.38_{-0.63}^{+0.87}$ & $243_{-20}^{+22}$ & --- & $-38.849$ \\
\hline
\multicolumn{14}{c}{Full Sample ($N=77$, no age constraint)} \\
\hline
\multirow{2}{*}{LN (Fixed $M,I$)} & Full & $9.50_{-3.50}^{+3.68}$ & $0.35_{-0.25}^{+0.39}$ & $0.41_{-0.27}^{+0.31}$ & $0.61_{-0.28}^{+0.25}$ & $427_{-189}^{+296}$ & $0.88_{-0.12}^{+0.12}$ & $6.34_{-2.45}^{+3.33}$ & --- & --- & $5.62_{-0.09}^{+0.09}$ & $0.60_{-0.07}^{+0.08}$ & $-66.507$ \\
 & Null & --- & --- & --- & --- & $351_{-152}^{+293}$ & $0.88_{-0.12}^{+0.12}$ & $4.26_{-1.98}^{+3.06}$ & --- & --- & $5.63_{-0.09}^{+0.09}$ & $0.60_{-0.07}^{+0.08}$ & $-66.505$ \\
\hline
\multirow{2}{*}{LN (Marg. $M,I$)} & Full & $9.33_{-3.38}^{+3.52}$ & $0.36_{-0.26}^{+0.38}$ & $0.41_{-0.27}^{+0.36}$ & $0.59_{-0.29}^{+0.28}$ & $459_{-220}^{+321}$ & $0.88_{-0.12}^{+0.12}$ & $5.94_{-2.55}^{+3.47}$ & $1.44_{-0.45}^{+0.62}$ & $1.32_{-0.53}^{+0.81}$ & $5.63_{-0.09}^{+0.09}$ & $0.60_{-0.07}^{+0.08}$ & $-66.501$ \\
 & Null & --- & --- & --- & --- & $359_{-156}^{+276}$ & $0.88_{-0.12}^{+0.12}$ & $4.11_{-1.80}^{+3.11}$ & $1.56_{-0.53}^{+0.60}$ & $1.27_{-0.55}^{+0.79}$ & $5.63_{-0.09}^{+0.09}$ & $0.60_{-0.07}^{+0.08}$ & $-66.496$ \\
\hline
\multirow{2}{*}{GA (Fixed $M,I$)} & Full & $9.70_{-3.78}^{+3.48}$ & $0.37_{-0.27}^{+0.40}$ & $0.37_{-0.26}^{+0.30}$ & $0.60_{-0.29}^{+0.26}$ & $447_{-226}^{+291}$ & $0.88_{-0.12}^{+0.12}$ & $6.26_{-2.74}^{+3.63}$ & --- & --- & $2.82_{-0.52}^{+0.68}$ & $117_{-24}^{+30}$ & $-65.765$ \\
 & Null & --- & --- & --- & --- & $348_{-146}^{+288}$ & $0.88_{-0.12}^{+0.12}$ & $4.23_{-1.94}^{+2.97}$ & --- & --- & $2.83_{-0.56}^{+0.78}$ & $116_{-26}^{+32}$ & $-65.787$ \\
\hline
\multirow{2}{*}{GA (Marg. $M,I$)} & Full & $9.76_{-3.72}^{+3.96}$ & $0.43_{-0.30}^{+0.36}$ & $0.41_{-0.26}^{+0.29}$ & $0.56_{-0.29}^{+0.29}$ & $456_{-209}^{+286}$ & $0.88_{-0.12}^{+0.12}$ & $6.10_{-2.42}^{+3.10}$ & $1.38_{-0.40}^{+0.65}$ & $1.45_{-0.62}^{+0.76}$ & $2.79_{-0.54}^{+0.63}$ & $118_{-24}^{+31}$ & $-65.803$ \\
 & Null & --- & --- & --- & --- & $360_{-164}^{+313}$ & $0.88_{-0.12}^{+0.12}$ & $4.09_{-1.92}^{+3.27}$ & $1.61_{-0.56}^{+0.59}$ & $1.22_{-0.52}^{+0.83}$ & $2.80_{-0.54}^{+0.69}$ & $117_{-25}^{+32}$ & $-65.749$ \\
\hline
\multirow{2}{*}{MA (Fixed $M,I$)} & Full & $8.99_{-3.13}^{+3.38}$ & $0.37_{-0.26}^{+0.37}$ & $0.42_{-0.27}^{+0.29}$ & $0.63_{-0.25}^{+0.24}$ & $420_{-185}^{+285}$ & $0.88_{-0.12}^{+0.12}$ & $6.01_{-2.29}^{+2.80}$ & --- & --- & $211_{-14}^{+15}$ & --- & $-70.619$ \\
 & Null & --- & --- & --- & --- & $347_{-140}^{+247}$ & $0.88_{-0.12}^{+0.12}$ & $4.25_{-1.80}^{+2.77}$ & --- & --- & $212_{-14}^{+15}$ & --- & $-70.625$ \\
\hline
\multirow{2}{*}{MA (Marg. $M,I$)} & Full & $9.82_{-3.71}^{+3.34}$ & $0.38_{-0.26}^{+0.37}$ & $0.42_{-0.27}^{+0.31}$ & $0.55_{-0.26}^{+0.27}$ & $399_{-176}^{+288}$ & $0.88_{-0.12}^{+0.12}$ & $6.09_{-2.29}^{+2.89}$ & $1.40_{-0.43}^{+0.61}$ & $1.30_{-0.52}^{+0.74}$ & $212_{-14}^{+15}$ & --- & $-70.624$ \\
 & Null & --- & --- & --- & --- & $326_{-125}^{+254}$ & $0.87_{-0.12}^{+0.12}$ & $4.52_{-2.01}^{+2.72}$ & $1.56_{-0.50}^{+0.61}$ & $1.18_{-0.47}^{+0.74}$ & $211_{-13}^{+15}$ & --- & $-70.627$ \\
\hline\hline
\end{tabular}%
}
\par\raggedright
\tablecomments{LN, GA, and MA denote Log-normal, Gamma, and Maxwellian velocity distributions. \emph{Marg.} denotes marginalization over $M_{\rm NS}$ and $I_{45}$. \emph{Fixed} adopts $M_{\rm NS}=1.4\,M_{\odot}$ and $I=10^{45}\,\mathrm{g\,cm^{2}}$. The null spin model sets $\Delta\Omega_{\rm rms}=0$. An em dash marks a fixed or inapplicable parameter.}
\label{tab1}
\end{table*}

For the neutron star structural parameters, we set the neutron star mass to $M_{\rm NS}=1.4\,M_{\odot}$ and the moment of inertia to $I=10^{45}\,{\rm g\,cm^{2}}$ in the ``fixed'' scenario. 
In the ``marginalized'' scenario, we allow these parameters
to vary uniformly within physically motivated priors: $M_{\rm NS}\in[0.8,2.5]\,M_{\odot}$ and $I_{45}\in[0.5,3.0]$, where $I_{45}\equiv I/(10^{45}\,{\rm g\,cm^2})$.

We employ uniform priors for all remaining model parameters (hereafter the baseline priors). The effective kick radius is constrained to $R_{\rm eff}^{\rm kick}\in[0.1,50]$ km. 
The torque-coupling factor is constrained to $\zeta_J\in[0,1]$, with wider $\zeta_J$ priors tested in Section~\ref{sec:sensitivity}. 
The effective geometric factors $\sin\alpha_{\rm eff}$ and $\sin\beta_{\rm eff}$ are constrained to [0.01,1.0]. 
The progenitor-inherited spin period is constrained to $P_{b,*}\in[10,5000]$ ms. For the Weibull distribution governing the birth period, we set the shape parameter $k_{w}\in$[0.1,5]. The spin-evolution factor
$f_{\rm evo}$ is constrained to $[1,50]$.

The natal-velocity distribution parameters are assigned uniform priors according to their functional forms:
for the Log-normal model, $\mu_{\rm kick}\in[4.0,7.5]$ and $\sigma_{\rm kick}\in[0.1,2.0]$;
for the Gamma model, $k_{\rm kick}\in[0.5,10.0]$ and $\theta_{\rm kick}\in[10,1000]~{\rm km~s^{-1}}$;
and for the Maxwellian model, $\sigma_{\rm M}\in[10,1500]~{\rm km~s^{-1}}$.
These broad ranges are chosen to span the low- to high-velocity range of the pulsar population.

The three velocity prescriptions are adopted to span both conventional and recently proposed descriptions of pulsar natal velocities: the Maxwellian model \citep{2005MNRAS.360..974H} serves as the standard reference, while the Log-normal \citep{2025A&A...700A..75D,2025ApJ...989L...8D} and Gamma models \citep{2026ApJ..1000..288L} are included to test recent statistical suggestions of non-Maxwellian pulsar velocity distributions.

We sample the posterior distribution $p(\theta|\{d_i\})$ using a custom parallelized Markov Chain Monte Carlo (MCMC) algorithm employing a Metropolis-Hastings stepping scheme. At each MCMC step, we simulate a synthetic population of $N_{\rm sim}=5000$ pulsars to construct the 2D KDE probability surface. To marginalize over the observational uncertainties, we generate 100 Monte Carlo ``error cloud'' realizations of the LSR-corrected transverse peculiar velocity for each observed pulsar by sampling its asymmetric parallax uncertainty.

To explore the parameter space and assess convergence, we run 300 independent MCMC chains in parallel. Each chain is initialized with a small random perturbation around a viable starting guess and evolves for 2,000 steps, resulting in a total of 600,000 likelihood evaluations per model configuration. We discard the first 30$\%$ of each chain as burn-in. We assess convergence by comparing the independent chains and find that the posterior medians remain stable after burn-in. The posterior median of the combined post-burn-in samples is reported as the central estimate, with uncertainties given by the 16th and 84th percentiles. The extended-prior on $\zeta_J$ runs discussed in Section~\ref{sec:sensitivity} use longer chains to explore the $\zeta_J$--$R_{\rm eff}^{\rm kick}$ degeneracy and are treated as exploratory.

For the Full--Null model comparison, we use separate nested-sampling runs with \texttt{dynesty} \citep{2020MNRAS.493.3132S} to obtain the maximum sampled log-likelihood in each model. These runs use $N_{\rm sim}=2\times10^4$ and pre-generated random variates held fixed within each comparison, with the same parameter priors as the main analysis. We define the Null model by setting $\Delta\Omega_{\rm rms}=0$ and using a parameter vector that excludes $R_{\rm eff}^{\rm kick}$, $\zeta_J$, $\sin\alpha_{\rm eff}$, and $\sin\beta_{\rm eff}$, while retaining all other parameters. In the Null model, $M_{\rm NS}$ and $I_{45}$ do not enter the likelihood, so their marginal posteriors should therefore be identical to their adopted priors. We retain these parameters in Table~\ref{tab1} solely for consistency with the parameter space of the marginalized Full model.
\begin{figure}[!t]
    \centering
         \includegraphics[width=\columnwidth]{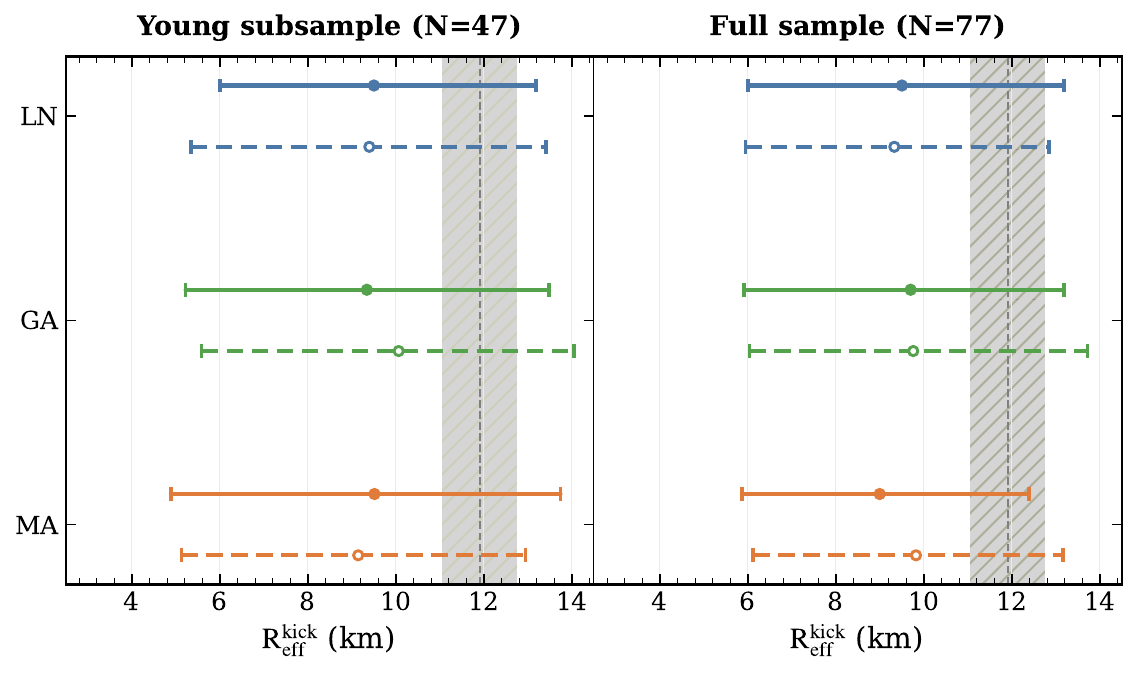}
         \caption{Posterior medians and 68$\%$ credible intervals of $R^{\rm kick}_{\rm eff}$ for the young subsample (N=47, $\tau_c \le 10\,{\rm Myr}$; left) and the full sample (N=77, right), under three natal velocity prescriptions: log-normal (LN), Gamma (GA), and Maxwellian (MA). Solid lines with filled circles denote models with fixed neutron-star mass and moment of inertia, while dashed lines with open circles denote models in which these structural parameters are marginalized over. The shaded vertical band highlights the $1\sigma$ observational constraint on the cold neutron-star radius ($11.9\pm0.85$~km) inferred from the joint equation--of--state analysis of the gravitational--wave event GW170817 \citep{2018PhRvL.121p1101A}. The medians are conditional on the $\zeta_J\in[0,1]$ prior, and the band is shown for scale only.}
         \label{image_1}
\end{figure}
\begin{figure*}[!t]
    \centering
         \includegraphics[width=\textwidth]{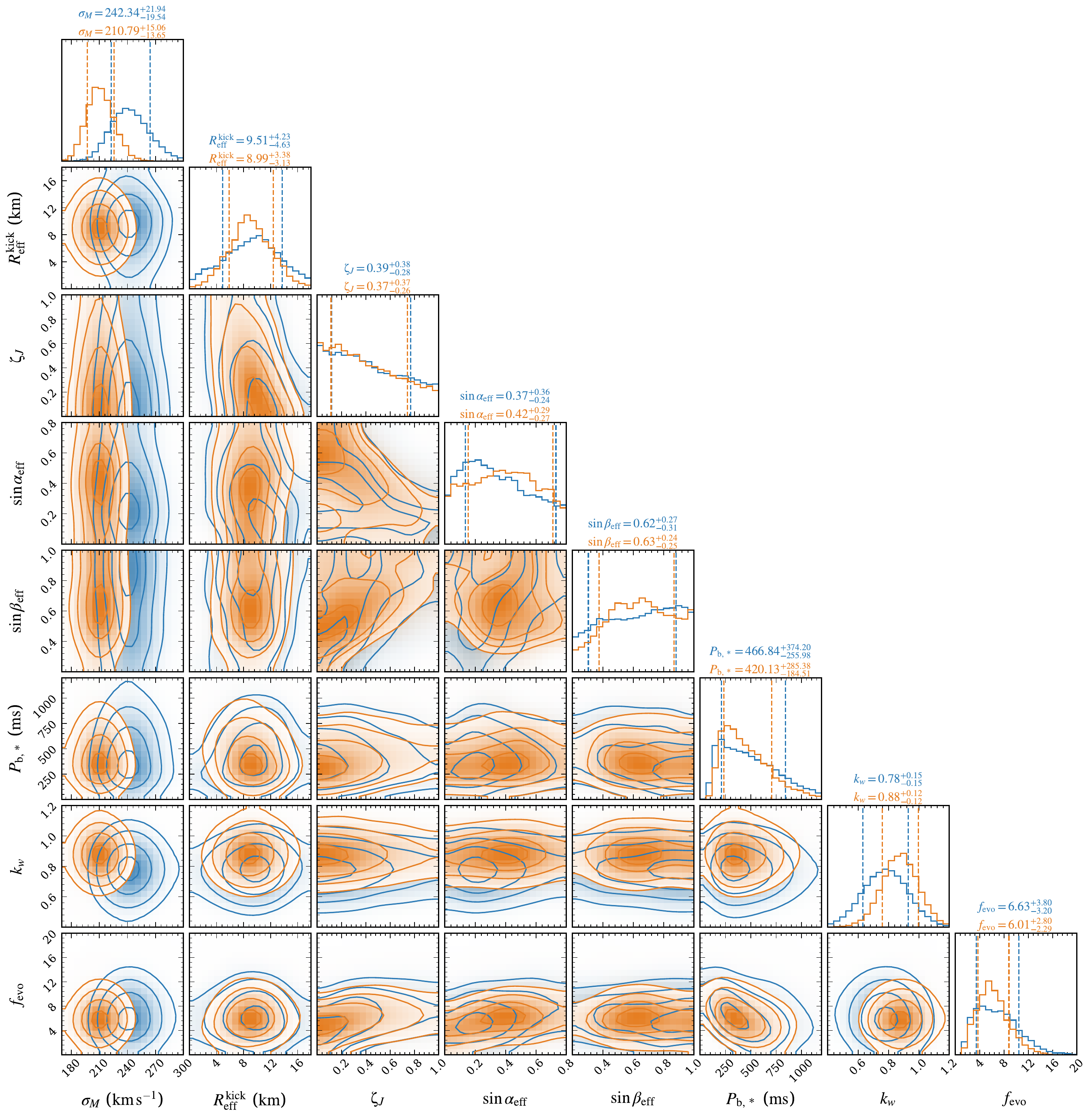}
         \caption{Posterior distributions of the Full model parameters under the baseline priors for the Maxwellian natal-velocity model with fixed neutron-star structural parameters, $M_{\rm NS}=1.4\,M_{\odot}$ and $I=10^{45}\,\mathrm{g\, cm^{2}}$. Orange and blue contours correspond to the full sample ($N=77$) and the young subsample ($N=47$, $\tau_c \le 10\,{\rm Myr}$), respectively.}
         \label{image_2}
\end{figure*}

\begin{figure*}[htbp]
    \centering
    \includegraphics[width=\textwidth]{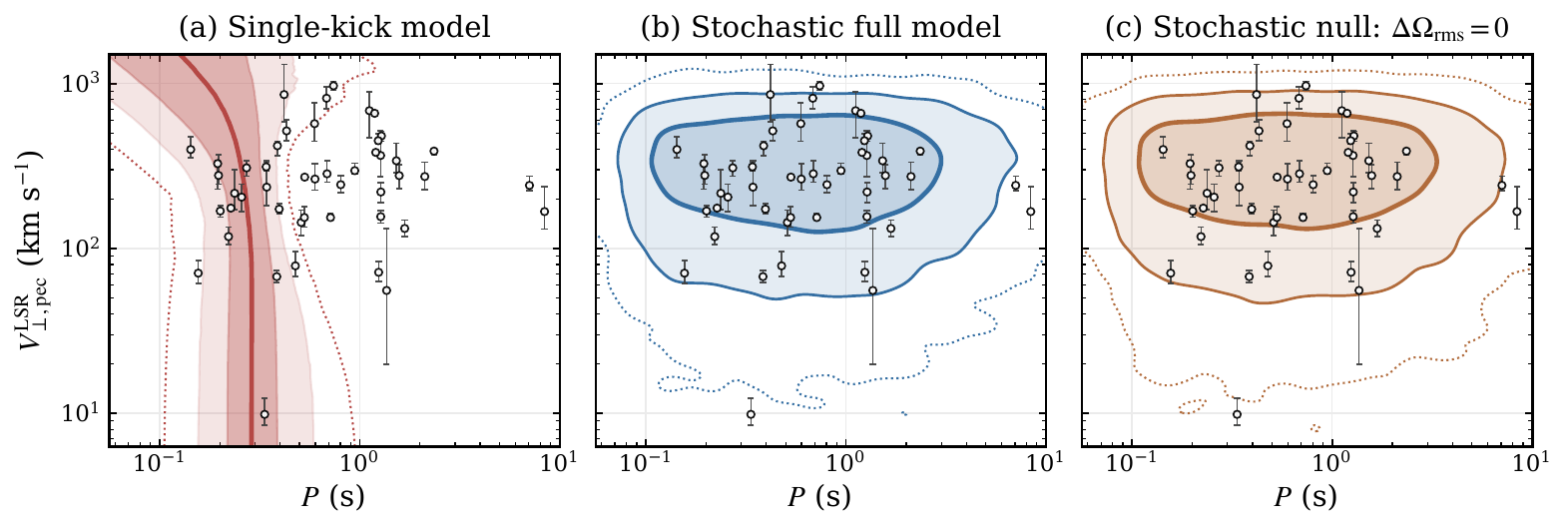}
    \caption{
    Posterior-predictive distributions in the $P$--$V_{\perp}$ plane for the young subsample ($N=47$, $\tau_c\le10\,{\rm Myr}$), comparing the single-kick and stochastic-kick frameworks. Hollow circles with error bars show the observed pulsar sample in all panels. (a) Our refit of the single-kick framework of \citet{2023ApJ...958..130F} (the red reference model in their Figure 1) to the present young-pulsar sample, using the same parallax-selected data and LSR-corrected transverse velocities adopted in this work; the solid red curve shows the posterior-median prediction.
    (b) Stochastic full model with the kick-induced spin-up contribution included under the baseline prior $\zeta_J\in[0,1]$. (c) Stochastic null model with $\Delta\Omega_{\rm rms}=0$. The two stochastic models adopt a Maxwellian 3D natal-velocity distribution with fixed $M$ and $I$. The inner and outer shaded regions indicate the $68\%$ and $95\%$ levels, respectively, corresponding to credible intervals in panel (a) and highest-density regions in the two stochastic-kick panels, while the dotted curves mark the $99.7\%$ boundaries in all panels.}
    \label{image_3}
\end{figure*}

\section{RESULTS}\label{sec:5}
\subsection{Effective kick radius}

In this subsection and Sections~\ref{5.2} and~\ref{5.3}, we present the Full model results under the baseline priors of Section~\ref{sec:4.5}, where $\zeta_J\in[0,1]$. The posterior medians of $R_{\rm eff}^{\rm kick}$ remain stable across the adopted model configurations. 
As summarized in Table~\ref{tab1}, they lie at $\sim9$--$10$ km for both the young subsample ($N=47$, $\tau_c\le10$ Myr) and the full sample ($N=77$), across all three natal-velocity distribution models and both treatments of $M$ and $I$. 
The corresponding 68\% credible intervals also largely overlap across configurations (Figure~\ref{image_1}). This stability indicates that the median of $R_{\rm eff}^{\rm kick}$ is only weakly sensitive to the adopted
velocity distribution model, sample selection, and treatment of neutron-star structural parameters. 

\subsection{Geometrical parameters and posterior distribution}\label{5.2}

The parameters $\zeta_J$, $\sin\alpha_{\rm eff}$, $\sin\beta_{\rm eff}$, and $P_{b,*}$ are less tightly constrained.
Across the 12 configurations, the posterior medians of $\zeta_J$ range from $0.35$ to $0.43$, but with broad credible intervals. The posterior medians of $\sin\alpha_{\rm eff}$ range from $0.37$ to $0.43$, while those of $\sin\beta_{\rm eff}$ range from $0.55$ to $0.63$ (see Table \ref{tab1}). The posterior medians of $P_{b,*}$ are $\sim400$--$500$ ms, with broad credible intervals. 

The Weibull shape parameter $k_w$ shows the clearest systematic shift between the two pulsar samples. 
For the young subsample, all models give $k_w\simeq0.78$--$0.79$, whereas for the full sample the posterior median is $k_w\simeq0.88$. 
This trend is illustrated in Figure \ref{image_2} and is robust against changes in the velocity model and the treatment of $M$ and $I$.

\subsection{Comparison with the single-kick framework}\label{5.3}

For comparison, we refit the single-kick framework of \cite{2023ApJ...958..130F} using the same young parallax--selected sample and LSR-corrected transverse velocities adopted for our stochastic-kick model.
Figure \ref{image_3} compares the fitted single-kick relation with the posterior-predictive distributions of the stochastic-kick model.
The single-kick prediction mainly follows the short-period pulsars but does not cover much of the observed long-period population.
By contrast, the stochastic-kick model produces a broader distribution in the $P$--$V_{\perp}$ plane.

\subsection{Sensitivity to the \texorpdfstring{$\zeta_J$}{Torque-Coupling} Prior Range}\label{sec:sensitivity}

\begin{figure}[htbp]
\centering
\includegraphics[width=\columnwidth]{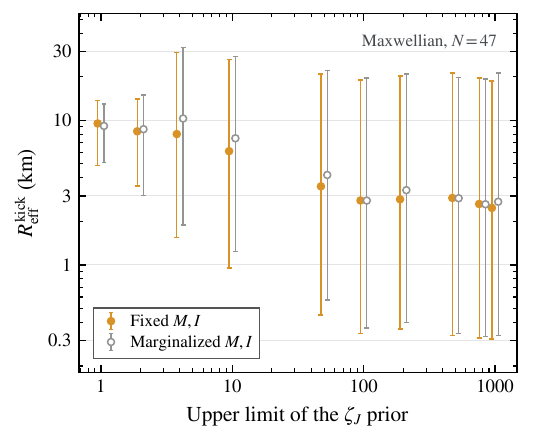}
\caption{Posterior distributions of $R_{\rm eff}^{\rm kick}$ for the young subsample ($N=47$, $\tau_c\le10\,{\rm Myr}$) under the Maxwellian natal-velocity model with different prior ranges $\zeta_{J}\in[0,\zeta_{J,\max}]$. From left to right, $\zeta_{J,\max}=1, 2, 4, 10, 50, 100, 200, 500, 800,$ and $1000$. Orange filled circles and gray open circles show fixed and marginalized $M,I$, respectively. Points and error bars indicate the median and central 68\% credible interval calculated from the posterior samples retained after burn-in. Small horizontal offsets separate the two configurations at the same prior limit.}
\label{fig:zeta_sensitivity}
\end{figure}

To assess the dependence of the effective radius on the $\zeta_J$ prior, we repeat the young-sample Maxwellian analysis with $\zeta_J\in[0,\zeta_{J,\max}]$, using $\zeta_{J,\max}=2,4,10,50,100,200,500,800,$ and $1000$. Both the fixed and marginalized $M,I$ configurations are included. Figure~\ref{fig:zeta_sensitivity} shows the posterior medians of effective radius, which decreases from $\sim9$ km at $\zeta_{J,\max}=1$ to $2.5$ km (fixed $M,I$) and $2.7$ km (marginalized $M,I$) at $\zeta_{J,\max}=1000$. However, the corresponding central 68$\%$ credible intervals of $R_{\rm eff}^{\rm kick}$ for $\zeta_{J,\max}=1000$ remain broad, spanning  $0.3$--$18.7$ km (fixed $M,I$) and $0.3$--$21.2$ km (Marginalized $M,I$). Equation~(\ref{eq7}) contains the product $\zeta_J R_{\rm eff}^{\rm kick}$, indicating a degeneracy between $\zeta_J$ and $R_{\rm eff}^{\rm kick}$.

The limiting posterior median of $R_{\rm eff}^{\rm kick}$ is set by the adopted priors. Because the likelihood depends on $\zeta_J$ and $R_{\rm eff}^{\rm kick}$ only through their product, integrating the likelihood over a uniform $\zeta_J$ prior gives a marginal radius posterior proportional to $1/R_{\rm eff}^{\rm kick}$ in the limit $\zeta_{J,\max}\to\infty$, under the uniform radius prior. The median of this distribution over $[0.1,50]$ km is the geometric mean of the bounds, $(0.1\times50)^{1/2}\simeq2.2$ km. For the runs with $\zeta_{J,\max}\geq100$, the posterior medians range from $2.5$ to $3.3$ km and lie close to this value. We treat the runs extending to $\zeta_{J,\max}=1000$ as a numerical prior-sensitivity test of this asymptotic degeneracy limit rather than an assumption that $\zeta_J\sim1000$ is physically realized. Under the fixed-$N$ bound following Equation~(\ref{eq:zeta}), reaching $\zeta_J\sim1000$ would require at least $10^6$ aligned torque impulses.

\subsection{Full--Null Comparison and Identifiability}\label{sec:nullcomp}

We compare the maximum sampled log-likelihoods of the full and null models to assess whether allowing for kick-induced spin-up improves the fit to the observed $P$--$V_{\perp}$ distribution. For the young subsample, the posterior-predictive distributions of the two models cover similar regions of the observed $P$--$V_{\perp}$ plane (Figure~\ref{image_3}). Across the 12 configurations, their maximum sampled log-likelihoods differ by less than $0.05$ (Table~\ref{tab1}). 
The null model is the $\zeta_J=0$ limit of the full model, so their global maximum log-likelihoods satisfy $\ln\mathcal{L}_{\max,\rm full}\geq\ln\mathcal{L}_{\max,\rm null}$. The small negative differences in Table~\ref{tab1} arise from finite exploration by the separate \texttt{dynesty} runs rather than a lower global maximum for the full model. Thus, including kick-induced spin-up does not improve the maximum-likelihood fit to the observed distribution.

We also calculate the Bayesian information criterion (BIC), $\mathrm{BIC}=k\ln N_{\rm obs}-2\ln\mathcal L_{\max}$ \citep{schwarz1978bic}, where $k$ is the number of model parameters and $N_{\rm obs}$ is the number of pulsars in the sample. The BIC difference between the full and null models is defined as
\begin{equation}
\Delta{\rm BIC}=(k_{\rm full}-k_{\rm null})\ln N_{\rm obs}
-2\Delta\ln\mathcal L_{\max},
\end{equation}
where $\Delta\ln\mathcal L_{\max}\equiv
\ln\mathcal L_{\max,\rm full}-\ln\mathcal L_{\max,\rm null}$, $\Delta k \equiv k_{\rm full}-k_{\rm null}=4$ in all configurations, and $N_{\rm obs}=47$ for the young sample and $77$ for the full sample (Table~\ref{tab1}). The resulting $\Delta{\rm BIC}$ values are $15.37$--$15.40$ for the young sample and $17.33$--$17.48$ for the full sample. The positive $\Delta{\rm BIC}$ values arise almost entirely from the penalty for the four additional parameters in the full model. In the marginalized configurations, $\Delta k$ reflects only the four omitted kick--spin parameters because $M_{\rm NS}$ and $I_{45}$ are retained in the sampled parameter space despite not entering the null likelihood. Excluding those two inactive parameters would raise $\Delta k$ to 6 and yield a larger nominal penalty. Because the degeneracy between $\zeta_J$ and $R_{\rm eff}^{\rm kick}$ violates the regularity conditions underlying the standard BIC approximation \citep{watanabe2013wbic}, these $\Delta$BIC values provide only a nominal parameter-count comparison rather than calibrated evidence for either model.

We further compare the posterior parameter estimates of the full and null models. The null model yields lower posterior medians of $P_{b,*}$ (326--373 ms) and $f_{\rm evo}$ (3.89--4.52) than the full model (399--471 ms and 5.91--6.79, respectively). In the null model, the shorter $P_{b,*}$ corresponds to faster progenitor-inherited rotation, as the kick-induced spin contribution is absent. The posterior medians of $k_w$ and the velocity-distribution parameters remain nearly unchanged between the two models. In the marginalized configurations, the posterior medians of $M_{\rm NS}$ and $I_{45}$ differ between the models, but their 68\% credible intervals overlap.

\section{DISCUSSION}\label{sec:6}

\subsection{Identifiability of Spin--Kick Coupling in the
\texorpdfstring{$P$--$V_\perp$}{P-Vperp} Plane}

In our model, the kick-induced spin contribution
is represented by the population-level RMS angular velocity
$\Delta\Omega_{\rm rms}$, while birth periods are drawn independently of individual natal velocities. The model therefore does not impose an
explicit source-by-source relation between an individual
pulsar's birth period and its natal velocity. Instead, the
kick-induced contribution modifies the predicted population
period distribution, and its effect can be partly compensated
by adjustments to the progenitor-spin parameter $P_{b,*}$
and the spin-evolution factor $f_{\rm evo}$. The data provide no evidence that the population-level kick-induced spin contribution improves the fit within the adopted model in the Full–Null comparison. This limited identifiability under the adopted model and observables does not rule out physical spin–kick coupling.

\subsection{Physical meaning of the effective kick radius}

Conditional on the Full model and the baseline priors, the posterior median of $R_{\rm eff}^{\rm kick}$ lies near $\sim9$--$10$ km across the 12 configurations.
In our model, this quantity represents a population-level effective RMS off-center kick radius rather than the literal offset of a single kick.
It therefore differs from the single-kick parameter $R_{\rm kick}=2.03^{+3.74}_{-1.69}$ km inferred by \cite{2023ApJ...958..130F}.
The two radii describe different physical quantities and cannot be compared directly.

Comparisons between $R_{\rm eff}^{\rm kick}$ and independent physical scales require caution and serve only as a scale reference. Under the baseline prior, the posterior medians of $R_{\rm eff}^{\rm kick}$ are close to the $5\text{--}10$ km offset inferred for PSR J0737$-$3039B by \citet{2011ApJ...742...81F}. Figure~\ref{image_1} shows that it is also close to the cold neutron-star radius inferred from GW170817 by \citet{2018PhRvL.121p1101A}. This scale is comparable to the $10\text{--}25$ km radius of the inner PNS convective region \citep{2020MNRAS.492.5764N} and smaller than the gain-region and ejecta scales \citep{2012ARNPS..62..407J}. However, we cannot interpret $R_{\rm eff}^{\rm kick}$ as an accurate measure of the neutron-star radius or the kick location for two reasons. First, the Full model does not improve the fit over the Null model and is disfavored by the nominal BIC comparison in Section~\ref{sec:nullcomp}. Second, $R_{\rm eff}^{\rm kick}$ is strongly degenerate with the torque-coupling factor $\zeta_J$.

The extended-prior tests in Section~\ref{sec:sensitivity} show this degeneracy directly. Equation~(\ref{eq7}) depends on $\zeta_J$ and $R_{\rm eff}^{\rm kick}$ only through the combination $\zeta_J R_{\rm eff}^{\rm kick}\sin\alpha_{\rm eff}/\sin\beta_{\rm eff}$. At fixed effective geometry, $\zeta_J>1$ gives net torque reinforcement and allows a smaller $R_{\rm eff}^{\rm kick}$ to produce the same $\Delta\Omega_{\rm rms}$. The lower posterior medians of $R_{\rm eff}^{\rm kick}$ under $\zeta_J\in[0,1000]$ therefore reflect the $1/R_{\rm eff}^{\rm kick}$ prior-driven limit of this degeneracy rather than an independent radius constraint.

\subsection{Effective Geometry, progenitor spin, and population constraints}\label{sec:progenitor}

Beyond $R_{\rm eff}^{\rm kick}$, the effective geometric and
torque-coupling parameters of the Full model under the baseline priors are only weakly constrained and should therefore be interpreted cautiously. 
The inferred $\sin\alpha_{\rm eff}\sim0.37$--$0.43$ lies below the illustrative RMS value $\langle\sin^{2}\alpha\rangle^{1/2}$ adopted by \citet{spruit1998birth}, but its broad posterior does
not support a clear departure from that reference geometry.
Similarly, $\sin\beta_{\rm eff}\sim0.55$--$0.63$ is below the
isotropic RMS expectation of $\sqrt{2/3}\simeq 0.82$, but is best regarded as a phenomenological population-level factor that allows the RMS projection relation to depart from its ideal isotropic expectation.
By contrast, $\zeta_J$ has no directly comparable
numerical counterpart in previous work, although partial cancellation among multiple off-center torque contributions is implicit in earlier multi-kick models \citep{2007ApJ...656..399W}.

The progenitor-spin parameter also remains weakly constrained, with posterior medians ranging from approximately 400 to 500 ms across the model configurations in the full model and from 326 to 373 ms in the null model. 
As $P_{b,*}$ is the period associated with the RMS angular velocity inherited from the progenitor core, direct comparison with empirical $P_{0}$ distributions is not appropriate. 
An order-of-magnitude estimate of the inherited period for the $i$th neutron star follows from angular-momentum conservation during core collapse, $P_{b,*,i}\sim P_{{\rm Fe},i}I_{{\rm NS},i}/I_{{\rm Fe},i}$, where $P_{{\rm Fe},i}$ and $I_{{\rm Fe},i}$ are the rotation period and moment of inertia of the precollapse iron core and $I_{{\rm NS},i}$ is the neutron-star moment of inertia. For $I\propto MR^{2}$ with comparable masses and structure coefficients, contraction from $R_{{\rm Fe},i}\sim10^{3}$ km to $R_{{\rm NS},i}\sim10$ km gives $P_{b,*,i}\sim10^{-4}P_{\rm Fe}$. Iron-core periods between $30$ s and $5\times10^{3}$ s \citep{2015ApJ...810..101F} then correspond to $P_{b,*,i}$ between $\sim3$ ms and $500$ ms, so the inherited spin can be rapid. This single-star estimate provides an order-of-magnitude estimate of the population parameter $P_{b,*}$ when representative progenitor and neutron-star properties are adopted.

The above angular-momentum conservation estimate is illustrative, because $P_{b,*}$ is defined from a population RMS angular velocity and the retained angular momentum depends on transport before and during collapse.
The posterior medians of \(P_{b,*}\) is longer than the typical natal neutron-star spin periods predicted by magnetic angular-momentum transport models
\citep{2005ApJ...626..350H,2019MNRAS.488.4338M}, but lies near the upper end of the broad $\sim 40-500$ ms range predicted for stochastic internal-gravity-wave (IGW) transport \citep{2015ApJ...810..101F}. 
More recent 3D simulations indicate that stochastic IGW spin-up may be less efficient, yielding substantially longer birth periods in some progenitors
\citep{2020MNRAS.497.4644M}. 

The reconstructed birth-period distribution provides a more direct
comparison with previous empirical studies.
The Weibull shape parameter $k_w$ shifts systematically
from $\simeq0.78$--$0.79$ for the young sample to $\simeq0.88$ for the full sample.
The difference in $k_{w}$ may reflect the longer spin-down histories of the older pulsars included in the full sample.
The posterior medians of $k_w$ are nearly unchanged between the full and null models (Section~\ref{sec:nullcomp}).
Since the numerical value of $k_{w}$ depends on the adopted
birth-period parameterization, we compare the reconstructed distributions
instead through their median, 90th percentile, and RMS period, obtaining
$P_{0,\rm median}\simeq65$--$97$ ms,
$P_{0,90\%}\simeq306$--$383$ ms, and
$P_{0,\rm rms}\simeq205$--$244$ ms for the full model. For comparison, the null model gives $P_{0,\rm rms}=P_{b,*}\simeq326$--$373$ ms.
These values are broadly consistent with previous empirical reconstructions, which favor birth-period scales ranging from tens to a few hundred milliseconds, with a broad tail extending to longer periods \citep{2006ApJ...643..332F,2012Ap&SS.341..457P,
2022MNRAS.514.4606I,2024ApJ...968..105D}.

The fitted natal-velocity parameters are also broadly consistent with previous pulsar studies. 
The posterior medians of the Maxwellian parameter $\sigma_{\rm M}$ span $211$--$243$ km s$^{-1}$ across the Full model and the Null model in Table~\ref{tab1}. This range lies toward the
lower end of earlier single-Maxwellian estimates
\citep{2005MNRAS.360..974H,2017A&A...608A..57V,
2020MNRAS.494.3663I}. For the young subsample ($N=47$, $\tau_c\le10$ Myr), our posterior medians of $242$--$243$ km s$^{-1}$ and their $68\%$ credible intervals are also broadly consistent with the single-Maxwellian fit of $\sigma=217\pm17$ km s$^{-1}$ obtained by \citet{2025ApJ...989L...8D} for 48 parallax pulsars with $\tau_c\le10$ Myr, while the log-normal parameters are comparable to recent astrometric and kinematic analyses
\citep{2025A&A...700A..75D,2025ApJ...989L...8D}.
The Gamma parameters are likewise compatible with those inferred
in our previous 3D pulsar analysis
\citep{2026ApJ..1000..288L}.

The marginalized neutron-star structural parameters in the Full model are also
consistent with independent astrophysical estimates. 
The marginalized $M_{\rm eff}$ posterior is consistent with characteristic neutron-star mass scales and recent birth-mass reconstructions \citep{2013ApJ...778...66K,2016ARA&A..54..401O,2025NatAs...9..552Y}, while $I_{\rm eff}$ is compatible with modern moment-of-inertia estimates for canonical-mass neutron stars
\citep{2018ApJ...868L..22L,2022MNRAS.515.5071M}.
Because both posteriors are broad and the kick-induced spin depends
primarily on $M_{\rm eff}/I_{\rm eff}$, these parameters should be
viewed as consistency checks rather than independent mass or equation of state (EOS)
constraints.

\subsection{Spin–kick geometry and directional information}

The present framework parameterizes the effective impulse and projection
geometry through $\sin\alpha_{\rm eff}$ and $\sin\beta_{\rm eff}$,
but it does not constrain the population distribution of the angle
between the final spin axis and the natal-velocity vector. 
Although the angular-momentum contribution from an individual off-center impulse is perpendicular to its corresponding momentum impulse, this local orthogonality does not fix the angle between the net kick and final spin, because the momentum and angular-momentum contributions are summed separately over multiple impulses and the final spin also includes the progenitor-inherited component.
Consequently, the observed spin–velocity alignment of some young pulsars is neither fitted nor ruled out by the present model. Addressing this information would require a vector-level population model that explicitly retains directional correlations among the impulse geometry, natal velocity, and progenitor spin.

\subsection{Caveats and outlook}\label{sec:6.4}

The inferred parameters are effective population descriptors rather than direct measurements of the detailed physics of individual supernova explosions. 
Several parameters, including $\zeta_{J}$, $\sin\alpha_{\rm eff}$, $\sin\beta_{\rm eff}$, and $P_{b,*}$, remain weakly constrained, as reflected in their broad posteriors in Figure \ref{image_2}. 
The stability of the $R_{\rm eff}^{\rm kick}$ medians across the tested configurations holds under the baseline priors (Section~\ref{sec:sensitivity}) and does not imply that the radius is better constrained than these parameters.

Our calculations with $M_{\rm eff}$ and $I_{\rm eff}$ either fixed or marginalized over test the sensitivity of the results to the adopted neutron-star structural scales, but do not account for a possible dependence of natal-kick velocity on remnant mass.
Physically motivated prescriptions, such as \citet{2020MNRAS.499.3214M}, instead treat remnant masses and natal kicks as joint probabilistic functions of progenitor-core properties.
If the same progenitor structure also influences the inherited spin, such correlations could contribute to an apparent period--velocity relation.
Modeling this effect would require a hierarchical progenitor--remnant framework with additional latent core-structure or core-mass variables, which cannot be constrained by the present period--velocity data alone. 

The sample is restricted to pulsars with measurable transverse velocities and reliable distances, so residual selection effects may still affect the inferred projection and period-distribution parameters. 
In addition, no lower cutoff is imposed on transverse velocity in our sample selection. 
A small number of low-velocity pulsars are therefore retained in the analysis rather than excluded a priori.
Within the stochastic-kick framework adopted here, such pulsars could be associated with intrinsically weak kicks, projection effects,
or low-kick formation channels such as electron-capture supernovae
\citep{2017PASA...34...56D}. 
Future progress will require both larger astrometric samples, especially for
young pulsars, and more realistic models that connect stochastic kicks,
kick duration, PNS evolution, and asymmetric ejecta dynamics within a
unified framework.

\section{CONCLUSIONS}\label{sec:conclusions}

We have developed a stochastic natal-kick framework relating the population RMS kick velocity to the RMS kick-induced spin. We used Bayesian population synthesis with a multivariate KDE likelihood to fit the joint period--velocity distribution of 77 parallax-selected isolated pulsars and a young subsample of 47 objects with $\tau_c \le 10$ Myr. For both samples, we tested three natal-velocity distributions and two treatments of neutron-star structural parameters.

The maximum sampled log-likelihoods of the Full model with a kick-induced spin contribution and the Null model without it differ by less than $0.05$ across all tested model configurations. The Full model is disfavored by nominal $\Delta \rm BIC_{Full-Null}$ values of about 15.4 for the young sample and 17.4 for the full sample. These values arise almost entirely from the penalty for the four additional parameters in the Full model, as shown in Section~\ref{sec:nullcomp}. The period--velocity data therefore provide no evidence for a kick-induced spin contribution.

The effective kick radius $R_{\rm eff}^{\rm kick}$ is degenerate with $\zeta_J$, so its posterior depends strongly on the $\zeta_J$ prior. This prior dependence and the disfavored status of the Full model mean that $R_{\rm eff}^{\rm kick}$ cannot be interpreted as an accurate measure of the neutron-star radius. Overall, this work extends the single-kick model of \citet{2023ApJ...958..130F} to multiple stochastic impulses and shows that current pulsar period and transverse-velocity observations give no indication of a coupling between spin and natal-kick magnitude.

\section{Acknowledgments}

We thank the anonymous referee for helpful comments that improved this manuscript. This work is supported by the National Key Research and Development Program of China (No.~2023YFC2206704), the Fundamental Research Funds for the Central Universities, and the Supplemental Funds for Major Scientific Research Projects of Beijing Normal University (Zhuhai) under Project ZHPT2025001. Xiaojin Liu is supported by the National Natural Science Foundation of China (No.~12503046).
Zhi-Qiang You is supported by the National Natural Science Foundation of China (Grant No.~12305059); The Startup Research Fund of Henan Academy of Sciences (No.~241841224); The Scientific and Technological Research Project of Henan Academy of Science (No.~20252345003); Joint Fund of Henan Province Science and Technology R\&D Program (No.~235200810111); Henan Province High-Level Talent Internationalization Cultivation (No.~20252645001).

\section*{Data Availability}
The data underlying this article, including the analysis scripts and the curated pulsar datasets, are available in a GitHub repository at \url{https://github.com/Astro-ZL/Pulsar_Stochastic_Kick_Spin}. The version associated with this manuscript is permanently
archived on Zenodo at
\dataset[doi:10.5281/zenodo.24851632]{https://doi.org/10.5281/zenodo.24851632}
\citep{li_2026_24851632}.
\appendix
\twocolumngrid
\renewcommand{\thesection}{A\arabic{section}}
\renewcommand{\theequation}{\thesection.\arabic{equation}}
\renewcommand{\theHsection}{appendix.\arabic{section}}
\renewcommand{\theHequation}{appendix.\arabic{section}.\arabic{equation}}

\section{Velocity Second Moments: Cross-Term Effects and Spin Constraints}\label{app:crossterm}
\subsection{Population-Averaged Second Moment}

Below we give a detailed derivation for Equation~({\ref{eq:3}}). Write the momentum of an impulse as
$\Delta\mathbf p_{ij}=p_{ij}\hat{\mathbf n}_{ij}$, where
$p_{ij}=|\Delta\mathbf p_{ij}|$ and $\hat{\mathbf n}_{ij}$ is a unit vector.
Let $\mathcal C_i=(M_i,N_i,\{p_{ij}\}_{j=1}^{N_i})$ and assume that the impulse directions are independent and isotropic conditional on $\mathcal C_i$.
For the $j$th and $k$th impulses $j\ne k$, take a fixed $\hat{\mathbf n}_{ij}$ as the polar axis and let $\theta$ be the angle to $\hat{\mathbf n}_{ik}$.
At fixed $\mathcal C_i$ and $\hat{\mathbf n}_{ij}$, the direction $\hat{\mathbf n}_{ik}$ is uniform on the sphere.
The uniform solid-angle probability element is $dP=\frac{\sin\theta}{4\pi}{d\theta d\phi}$.
Integrating over the azimuth $\phi$ gives the density $p(\theta)=\frac{1}{2}{\sin\theta}$ on $[0,\pi]$ for every $\hat{\mathbf n}_{ij}$.
By the definition of conditional expectation
\begin{equation}
\mathbb E[
\hat{\mathbf n}_{ij}\cdot\hat{\mathbf n}_{ik}
\mid\mathcal C_i,\hat{\mathbf n}_{ij}]
=
\int_0^\pi\cos\theta\,p(\theta)\,d\theta=0.
\end{equation}
Averaging this conditional expectation over $\hat{\mathbf n}_{ij}$ by the law of iterated expectations \citep[Section~4.1]{durrett2019probability} gives
\begin{equation}
\mathbb E[
\hat{\mathbf n}_{ij}\cdot\hat{\mathbf n}_{ik}
\mid\mathcal C_i]=
\mathbb E_{\hat{\mathbf n}_{ij}\mid\mathcal C_i}
\left[
\mathbb E[
\hat{\mathbf n}_{ij}\cdot\hat{\mathbf n}_{ik}
\mid\mathcal C_i,\hat{\mathbf n}_{ij}]
\right]=0.
\end{equation}
Each dot product in Equation~(\ref{eq2}) is $\Delta\mathbf p_{ij}\cdot\Delta\mathbf p_{ik}=p_{ij}p_{ik}\,\hat{\mathbf n}_{ij}\cdot\hat{\mathbf n}_{ik}$.
At fixed $\mathcal C_i$, the magnitudes are constants, so each cross term has zero conditional mean by the preceding result.
Averaging Equation~(\ref{eq2}) over the directions leaves
\begin{equation}
\mathbb E[V_i^2\mid\mathcal C_i]
=\frac{1}{M_i^2}\sum_{j=1}^{N_i}p_{ij}^2.
\end{equation}
Averaging the conditional second moment over the population distribution of $\mathcal C_i$ by the same law yields Equation~(\ref{eq:3}).

\subsection{Finite-Sample Cross Terms and Correlated Directions}

For a finite sample, define
$\overline{V^2}=N_{\rm psr}^{-1}\sum_i V_i^2$ and
$\widehat D_v=N_{\rm psr}^{-1}\sum_iM_i^{-2}\sum_jp_{ij}^2$.
Their difference contains the realized cross terms

\begin{equation}
\overline{V^2}-\widehat D_v
=\frac{2}{N_{\rm psr}}\sum_i\frac{1}{M_i^2}
\sum_{j<k}\Delta\mathbf p_{ij}\cdot\Delta\mathbf p_{ik}.
\end{equation}

The expectation of this difference is zero under the stated assumptions.
The difference need not vanish in an individual finite sample.

Isotropy of individual impulse directions alone does not ensure a vanishing cross-term expectation without conditional independence. For four impulses of equal magnitude $p$ at fixed $M_i$, the diagonal sum in Equation~(\ref{eq2}) is $4p^2$.
Two opposed pairs along $\pm\hat{\mathbf x}$ and $\pm\hat{\mathbf y}$ give a cross contribution of $2(-p^2-p^2)=-4p^2$, yielding $V_i=0$.
For four aligned impulses, the six dot products give a cross contribution of $2\times6p^2=12p^2$, yielding $V_i^2=16p^2/M_i^2$.
A common uniform random rotation of either configuration makes each direction isotropic and preserves the cross terms.
For four independent isotropic directions, the mean cross contribution vanishes and $\mathbb E[V_i^2]=4p^2/M_i^2$ at fixed $M_i$ and $p$. Thus, the cross-term cancellation underlying Equation~(\ref{eq:3}) follows from conditional independence together with isotropy, rather than from isotropy of the individual impulse directions alone.

\subsection{Velocity-Coupling Factor and the Spin Constraint}

To quantify the net effect of the cross terms on the population velocity second moment, we introduce a non-negative velocity-coupling factor \(\zeta_V\), defined as the ratio of the full second moment to its diagonal-only counterpart, provided the latter is nonzero:

\begin{equation}
\zeta_V^2\equiv
\frac{\langle V^2\rangle}
{\left\langle M^{-2}\sum_{j=1}^{N}|\Delta\mathbf p_j|^2\right\rangle}
=
\frac{\langle V^2\rangle}{\langle V^2\rangle_{\rm diag}},
\label{eq:zetaV}
\end{equation}

where $\langle V^2\rangle \equiv
\langle M^{-2}|\sum_{j=1}^{N}
\Delta\mathbf p_j|^2\rangle$ is the population-averaged second moment of the kick speed, and $\langle V^2\rangle_{\rm diag}$ is the right-hand side of Equation~(\ref{eq:3}).
The opposed, aligned, and independent examples give $\zeta_V=0$, $2$, and $1$, respectively.
Applying the factorization from Equation~(\ref{eq:4}) to $\langle V^2\rangle_{\rm diag}$ yields

\begin{equation}
\langle V^2\rangle
=
\zeta_V^2\langle M^{-2}\rangle\langle N\rangle\langle\Delta p^2\rangle .
\label{eq:zetaV2}
\end{equation}

For $\zeta_V>0$, substituting  the expression for $\langle N \rangle \langle \Delta p^{2} \rangle$ from Equation~(\ref{eq:zetaV2}) into Equation~(\ref{eq:8}), applying Equation~(\ref{eq:5}) for the transverse projection, and taking the square root gives Equation~(\ref{eq7}) with $\zeta_J/\zeta_V$ in place of $\zeta_J$.
For complete recoil cancellation ($\zeta_V=0$), this ratio is undefined.

\renewcommand{\thefigure}{A\arabic{figure}}
\setcounter{figure}{0}

\section{LSR-corrected transverse velocities}
\label{app:lsr}
\setcounter{equation}{0} 

In the heliocentric frame, the observed velocity is
\begin{equation}
    \mathbf{v}_{\mathrm{obs}}=\mathbf{v}_{\mathrm{psr}}-\mathbf{v}_{\odot},
\end{equation}
where $\mathbf{v}_{\mathrm{psr}}$ and $\rm \mathbf{v}_{\odot}$ are the pulsar and Solar velocities, which are decomposed as
\begin{equation}
    \mathbf{v}_{\mathrm{psr}} = \mathbf{v}_{c,\mathrm{psr}} + \mathbf{v}_{\mathrm{pec}}, \qquad  \mathbf{v}_{\odot} = \mathbf{v}_{c,\odot} + \mathbf{v}_{\odot,\mathrm{pec}}. 
\end{equation}
Here, \(\mathbf{v}_{\odot,\mathrm{pec}}\) and \(\mathbf{v}_{\mathrm{pec}}\) are the Solar and pulsar peculiar velocities, respectively, while \(\mathbf{v}_{c,\odot}\) and \(\mathbf{v}_{c,\mathrm{psr}}\) are the Galactic circular-rotation velocities at the Solar and pulsar positions. 
The pulsar peculiar velocity is therefore
\begin{equation} 
\mathbf{v}_{\mathrm{pec}} = \mathbf{v}_{\mathrm{obs}} + \mathbf{v}_{c,\odot} + \mathbf{v}_{\odot,\mathrm{pec}} - \mathbf{v}_{c,\mathrm{psr}} . 
\label{eq:vpec_lsr}
\end{equation} 

We use Astropy 6.1.7 to transform the astrometric quantities to a Galactocentric phase-space coordinate, using the Galactocentric parameter set
\texttt{v4.0}, with \(R_0=8.122~{\rm kpc}\),
\(z_\odot=20.8~{\rm pc}\), and
\(\mathbf{v}_\odot=(12.9,245.6,7.78)~{\rm km\,s^{-1}}\).
We adopt an azimuthal Solar peculiar velocity of
\(V_{\odot,\rm pec,y}=12.24~{\rm km\,s^{-1}}\) \citep{2010MNRAS.403.1829S}, giving a circular speed \(V_c=245.6-12.24=233.36~{\rm km\,s^{-1}}\). A flat Galactic rotation curve is assumed.

\begin{figure*}[htbp]
    \centering
    \includegraphics[width=\textwidth]{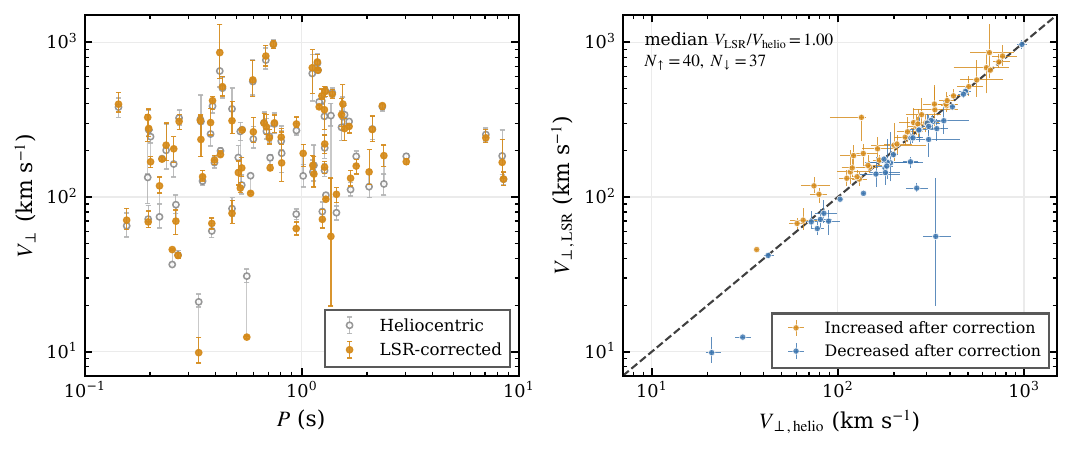}
    \caption{Comparison of the heliocentric transverse velocity and the LSR-corrected transverse peculiar velocity for the 77 pulsars used in this work. (a) Velocity correction in the $P$--$V_{\perp}$ plane: gray points with error bars show the raw heliocentric transverse velocities, while orange points show the LSR-corrected transverse peculiar velocities; thin lines connect the two values of the same pulsar to visualize the direction and magnitude of the correction. (b) Source-by-source comparison: each point shows the heliocentric velocity against its LSR-corrected value on logarithmic axes, with the dashed line marking the 1:1 relation. Orange and blue points indicate pulsars whose corrected velocity is increased ($N_\uparrow$) or decreased ($N_\downarrow$) relative to the heliocentric value. The median ratio $V_{\rm LSR}/V_{\rm helio}$ is printed in the upper left.}
    \label{image_A1}
\end{figure*}

For each pulsar, we use the Galactic coordinates \((l,b)\), parallax
\(\varpi\), and ICRS proper-motion components
\((\mu_{\alpha^\ast},\mu_\delta)\). 
These coordinates are listed in Table~\ref{taba1}. 
The Galactic coordinates \((l,b)\) are first transformed to ICRS coordinates before the phase-space coordinates are constructed.
For each accepted parallax draw, the distance is calculated as \(d=1/\varpi\).
Since the radial velocity is unknown for most pulsars, we set \(v_r=0\) when constructing the phase-space coordinates. 
The source is then transformed to the Galactocentric frame to obtain
\begin{equation}
\mathbf{v}_{\mathrm{GC}}
=
\mathbf{v}_{\mathrm{GC}}
(l,b,d,\mu_{\alpha^\ast},\mu_\delta,v_r=0).
\end{equation}

At the pulsar position, the peculiar velocity is
\begin{equation}
\mathbf{v}_{\mathrm{pec}}
=
\mathbf{v}_{\mathrm{GC}}
-
\mathbf{v}_{c,\rm psr}.
\end{equation}

Only the component perpendicular to the line of sight is used in the likelihood. 
We define
\begin{equation} 
\hat{\mathbf{n}} = \frac{\mathbf{x}-\mathbf{x}_{\odot}} {|\mathbf{x}-\mathbf{x}_{\odot}|}
\end{equation}
as the unit vector from the Sun to the pulsar in the Galactocentric frame. The LSR-corrected transverse peculiar velocity vector is 
\begin{equation} 
\mathbf{v}_{\perp,\rm pec} = \mathbf{v}_{\rm pec} - (\mathbf{v}_{\rm pec}\cdot\hat{\mathbf{n}})\hat{\mathbf{n}}, 
\end{equation} 
with
\begin{equation} 
V_{\perp,\rm pec}^{\rm LSR} = |\mathbf{v}_{\perp,\rm pec}| . 
\end{equation} 
Since the unknown radial-velocity contribution is parallel to the line of sight, it is removed by the transverse projection and does not affect $V_{\perp,\rm pec}^{\rm LSR}$.

In practice, we generate 100 realizations of
\(V_{\perp,\rm pec}^{\rm LSR}\) for each pulsar by sampling its asymmetric
parallax uncertainty distribution while holding the measured proper motions
fixed, and repeating the above transformation.
Non-positive parallax draws are discarded and resampled until 100 valid realizations are obtained, with \(d=1/\varpi\) calculated for each accepted draw.
These samples form the
velocity error cloud used in the KDE likelihood. 
Thus, \(V_{\perp,\rm pec}^{\rm LSR}\) replaces the raw heliocentric transverse velocity as the observed velocity input to the likelihood.
Equation~(\ref{eq:5}) remains the population-level
projection relation between the model three-dimensional natal velocity and
its transverse component, while \(\sin\beta_{\rm eff}\) remains an
effective projection factor. Figure~\ref{image_A1} compares the
heliocentric and LSR-corrected transverse velocities in the \(P\)--\(V_{\perp}\) plane and source by source.
\onecolumngrid
\section{Pulsar Sample}

Table~\ref{taba1} lists the pulsars used in this work, together with their spin periods, parallax measurements, proper-motion components, characteristic ages, Galactic coordinates, observing techniques, and literature references. The LSR-corrected transverse peculiar velocities used in the likelihood
analysis are derived from these astrometric measurements following the
procedure described in Appendix~\ref{app:lsr}.

\renewcommand{\thetable}{A\arabic{table}}
\setcounter{table}{0}
\twocolumngrid
\setlength{\LTcapwidth}{\textwidth}
\setlength{\tabcolsep}{5pt}
\begin{longtable}{lccccccccc}
\caption{Pulsar Parameters Used in This Work}\\
\toprule
\colhead{Jname} &
\colhead{$P$} &
\colhead{$\varpi$} &
\colhead{$\mu_{\rm \alpha^{*}}$} &
\colhead{$\mu_{\rm \delta}$}&
\colhead{$\tau_c$} &
\colhead{$l$}&
\colhead{$b$}&
\colhead{Technique} &
\colhead{Reference} \\
\colhead{} &
\colhead{(s)} &
\colhead{(mas)} &
\colhead{(mas yr$^{-1}$)} &
\colhead{(mas yr$^{-1}$)} &
\colhead{(yr)} &
\colhead{(deg)}&
\colhead{(deg)}&
\colhead{} &
\colhead{} \\
\midrule
\endfirsthead

\caption[]{Pulsar Parameters Used in This Work---continued}\\
\toprule
\colhead{Jname} &
\colhead{$P$} &
\colhead{$\varpi$} &
\colhead{$\mu_{\rm \alpha^{*}}$} &
\colhead{$\mu_{\rm \delta}$}&
\colhead{$\tau_c$} &
\colhead{$l$}&
\colhead{$b$}&
\colhead{Technique} &
\colhead{Reference} \\
\colhead{} &
\colhead{(s)} &
\colhead{(mas)} &
\colhead{(mas yr$^{-1}$)} &
\colhead{(mas yr$^{-1}$)} &
\colhead{(yr)} &
\colhead{(deg)}&
\colhead{(deg)}&
\colhead{} &
\colhead{} \\
\midrule
\endhead

\midrule
\multicolumn{8}{r}{} \\
\endfoot

\bottomrule
\multicolumn{10}{@{}l@{}}{%
\parbox[t]{\textwidth}{\footnotesize
\emph{Note.} References are:
(1) \cite{2009ApJ...698..250C};
(2) \cite{2019ApJ...875..100D};
(3) \cite{2004ApJ...604..339C};
(4) \cite{2007Ap&SS.308..225F};
(5) \cite{2003ApJ...593L..89B};
(6) \cite{2007ApJ...660.1428K};
(7) \cite{2002ApJ...571..906B};
(8) \cite{2016MNRAS.458.1289L};
(9) \cite{2001ApJ...550..287C};
(10) \cite{1990Natur.343..240B};
(11) \cite{2024ApJ...971L..13D};
(12) \cite{2007Ap&SS.308..191V};
(13) \cite{2009ApJ...701.1243D}.
}}\\
\endlastfoot
J0034$-$0721 & 0.943 & $0.93^{+0.08}_{-0.07}$ & 10.37 & --11.13 & $3.65\times10^{7}$ &  110.420 & --69.815&VLBI & 1 \\
J0040+5716 & 1.118 & $0.102^{+0.051}_{-0.025}$ & 12.39 & --5.40  & $6.15\times10^{6}$ & 121.452  & --5.567&VLBI & 2 \\
J0055+5117 & 2.115 & $0.35^{+0.06}_{-0.06}$ & 10.47 & --17.40 & $3.51\times10^{6}$ & 123.621 &  --11.576&VLBI & 2 \\
J0102+6537 & 1.679 & $0.4^{+0.04}_{-0.04}$ & 9.24 & 1.77 & $4.47\times10^{6}$ & 124.080 &  2.773&VLBI & 2 \\
J0108$-$1431 & 0.808 & $4.2^{+1.4}_{-1.4}$ & 75 & --152.5 & $3.22\times10^{8}$ & 
140.930  & --76.815&VLBI & 2 \\
J0108+6608 & 1.284 & $0.47^{+0.04}_{-0.03}$ & --32.75 & 35.15 & $1.56\times10^{6}$ & 124.646  & 3.328&VLBI & 2 \\
J0139+5814 & 0.272 & $0.37^{+0.04}_{-0.04}$ & --19.11 & --16.60 & $4.03\times10^{5}$ & 129.216  & --4.044&VLBI & 1 \\
J0147+5922 & 0.196 & $0.49^{+0.04}_{-0.09}$ & --6.39 & 3.80 & $1.21\times10^{7}$ & 130.059 &  --2.723&VLBI & 2 \\
J0157+6212 & 2.352 & $0.554^{+0.039}_{-0.024}$ & 1.57 & 44.80 & $1.97\times10^{5}$ & 130.586 &  0.326&VLBI & 2 \\
J0323+3944 & 3.032 & $1.05^{+0.04}_{-0.04}$ & 26.50 & --30.77 & $7.56\times10^{7}$ & 152.180 &  --14.338 &VLBI & 2 \\
J0332+5434 & 0.715 & $0.595^{+0.02}_{-0.025}$ & 16.97 & --10.37 & $5.53\times10^{6}$ & 144.995 &  --1.221 & VLBI & 2 \\
J0335+4555 & 0.269 & $0.409^{+0.022}_{-0.027}$ & --3.66 & --0.08 & $5.8\times10^{8}$  & 150.348  & --8.038 & VLBI & 2 \\
J0357+5236 & 0.197 & $0.305^{+0.029}_{-0.077}$ & 13.88 & --10.61 & $6.55\times10^{6}$ & 149.099  & --0.522 & VLBI & 2 \\
J0358+5413 & 0.156 & $0.91^{+0.16}_{-0.16}$ & 9.3 & 8.3 & $5.64\times10^{5}$ & 148.190 &  0.811 & VLBI & 3 \\
J0406+6138 & 0.595 & $0.22^{+0.05}_{-0.06}$ & 12.40 & 22.74 & $1.69\times10^{6}$ & 144.025 &  7.046 & VLBI & 2 \\
J0454+5543 & 0.341 & $0.84^{+0.04}_{-0.05}$ & 53.34 & --17.56 & $2.28\times10^{6}$ & 152.617 &  7.547  & VLBI & 1 \\
J0538+2817 & 0.143 & $0.72^{+0.12}_{-0.09}$ & --23.57 & 52.87 & $6.18\times10^{5}$ & 179.719  & --1.686 &VLBI & 1 \\
J0601$-$0527 & 0.396 & $0.48^{+0.04}_{-0.04}$ & --7.36 & --15.24 & $4.82\times10^{6}$ &  212.199  & --13.481 &VLBI & 2 \\
J0614+2229 & 0.335 & $0.282^{+0.022}_{-0.031}$ & --0.24 & --1.25 & $8.93\times10^{4}$ & 188.795  & 2.394&VLBI & 2 \\
J0629+2415 & 0.477 & $0.33^{+0.04}_{-0.05}$ & 3.56 & --4.68 & $3.78\times10^{6}$ & 188.817  & 6.223&VLBI & 2 \\
J0630$-$2834 & 1.244 & $3^{+0.4}_{-0.4}$ & --46.3 & 21.3 & $2.74\times10^{6}$ &236.952  & --16.758 &VLBI & 2 \\
J0633+1746 & 0.237 & $4^{+1.3}_{-1.3}$ & 138 & 97 & $3.42\times10^{4}$ & 
195.134 &  4.266 & Optical & 4 \\
J0659+1414 & 0.385 & $3.47^{+0.36}_{-0.36}$ & 44.1 & --2.4 & $1.11\times10^{5}$ & 201.108 &  8.258 &VLBI & 5 \\
J0720$-$3125 & 8.391 & $2.77^{+0.89}_{-0.89}$ & --93.3 & 52.8 & $1.9\times10^{6}$ & 
244.158 &  --8.165 & Optical & 6 \\
J0729$-$1836 & 0.51 & $0.49^{+0.1}_{-0.08}$ & --13.06 & 13.30 & $4.26\times10^{4}$ & 233.760  & --0.341 &VLBI & 2 \\
J0814+7429 & 1.292 & $2.31^{+0.04}_{-0.04}$ & 24.02 & --44 & $1.22\times10^{8}$ & 139.998 &  31.618 &VLBI & 7 \\
J0820$-$1350 & 1.238 & $0.51^{+0.03}_{-0.04}$ & 21.64 & --39.44 & $9.32\times10^{6}$ & 235.890  & 12.595 &VLBI & 1 \\
J0826+2637 & 0.531 & $2.01^{+0.013}_{-0.009}$ & 63 & --96.75 & $4.92\times10^{6}$ & 196.964  & 31.743 &VLBI & 2 \\
J0837+0610 & 1.274 & $1.63^{+0.15}_{-0.15}$ & 2 & 51 & $2.97\times10^{6}$ & 
219.721 &  26.272 &VLBI & 8 \\
J0922+0638 & 0.431 & $0.83^{+0.13}_{-0.13}$ & 18.80 & 86.40 & $4.97\times10^{5}$ &  225.420  & 36.392 &VLBI & 9 \\
J0953+0755 & 0.253 & $3.82^{+0.07}_{-0.07}$ & --2.09 & 29.46 & $1.74\times10^{7}$ & 228.908 &  43.697 & VLBI & 7 \\
J1136+1551 & 1.188 & $2.687^{+0.018}_{-0.016}$ & --73.77 & 366.58 & $5.04\times10^{6}$ &241.895 &  69.196 & VLBI & 2 \\
J1239+2453 & 1.382 & $1.16^{+0.08}_{-0.08}$ & --104.50 & 49.40 & $2.28\times10^{7}$ & 252.450 &  86.541 & VLBI & 7 \\
J1321+8323 & 0.67 & $0.97^{+0.04}_{-0.14}$ & --52.66 & 32.45 & $1.87\times10^{7}$ &  121.887 &  33.672 & VLBI & 2 \\
J1456$-$6843 & 0.263 & $2.2^{+0.3}_{-0.3}$ & --39.50 & --12.30 & $4.22\times10^{7}$ & 
313.868 &  --8.543 &VLBI & 10 \\
J1509+5531 & 0.74 & $0.47^{+0.03}_{-0.03}$ & --73.64 & --62.65 & $2.34\times10^{6}$ & 91.325  &  52.287 &VLBI & 1 \\
J1532+2745 & 1.125 & $0.62^{+0.03}_{-0.1}$ & 1.50 & 18.93 & $2.29\times10^{7}$ & 43.481  &  54.495 &VLBI & 2 \\
J1543+0929 & 0.748 & $0.13^{+0.02}_{-0.02}$ & --7.61 & --2.87 & $2.73\times10^{7}$ & 17.811  &  45.775  &VLBI & 1 \\
J1543$-$0620 & 0.709 & $0.322^{+0.028}_{-0.045}$ & --16.79 & --0.30 & $1.29\times10^{7}$ &  0.566   &  36.608 &VLBI & 2 \\
J1559$-$4438 & 0.257 & $0.384^{+0.081}_{-0.081}$ & 1.52 & 13.15 & $3.99\times10^{6}$ &  334.540  & 6.367&VLBI & 2 \\
J1607$-$0032 & 0.422 & $0.91^{+0.029}_{-0.046}$ & --26.47 & --27.50 & $2.18\times10^{7}$ & 10.715  &  35.466 &VLBI & 2 \\
J1623$-$0908 & 1.276 & $0.59^{+0.1}_{-0.1}$ & --10.76 & 23.56 & $7.84\times10^{6}$ & 5.297   &  27.178&VLBI & 2 \\
J1645$-$0317 & 0.388 & $0.252^{+0.028}_{-0.019}$ & --1.03 & 20.50 & $3.46\times10^{6}$ & 14.114  &  26.062 &VLBI & 2 \\
J1703$-$1846 & 0.804 & $0.35^{+0.05}_{-0.05}$ & --0.73 & 16.92 & $7.36\times10^{6}$ & 3.229   &  13.561 &VLBI & 2 \\
J1735$-$0724 & 0.419 & $0.15^{+0.04}_{-0.04}$ & 0.82 & 20.63 & $5.47\times10^{6}$ & 17.271  &  13.284&VLBI & 2 \\
J1741$-$0840 & 2.043 & $0.28^{+0.05}_{-0.06}$ & 0.41 & 6.90 & $1.42\times10^{7}$ & 16.955   & 11.304 &VLBI & 2 \\
J1754+5201 & 2.391 & $0.16^{+0.029}_{-0.022}$ & --3.95 & 1.11 & $2.42\times10^{7}$ & 79.608  &  29.628 &VLBI & 2 \\
J1818$-$1607 & 1.363 & $0.12^{+0.02}_{-0.02}$ & --3.57 & --7.72 & $5.16 \times 10^{2}$ & 14.815  &  --0.138 &VLBI & 11 \\
J1820$-$0427 & 0.598 & $0.35^{+0.05}_{-0.06}$ & --7.31 & 15.89 & $1.5\times10^{6}$ & 25.457 &  4.733  &VLBI & 2 \\
J1833$-$0338 & 0.687 & $0.41^{+0.05}_{-0.07}$ & --17.34 & 15 & $2.62\times10^{5}$ & 27.657  &  2.272 &VLBI & 2 \\
J1840+5640 & 1.653 & $0.657^{+0.065}_{-0.008}$ & --31.21 & --29.10 & $1.75\times10^{7}$ & 86.078  &  23.819 &VLBI & 2 \\
J1856$-$3754 & 7.055 & $6.2^{+0.6}_{-0.6}$ & 325.90 & --59.22 & $3.76\times10^{6}$ & 358.599  & --17.215 &Optical & 12 \\
J1901$-$0906 & 1.782 & $0.51^{+0.07}_{-0.04}$ & --7.54 & --18.20 & $1.72\times10^{7}$ & 25.979  &  --6.441 &VLBI & 2 \\
J1913+1400 & 0.521 & $0.185^{+0.027}_{-0.023}$ & --5.28 & --8.94 & $1.03\times10^{7}$ & 47.881  &  1.592 & VLBI & 2 \\
J1917+1353 & 0.195 & $0.142^{+0.068}_{-0.007}$ & --1.28 & 3.81 & $4.29\times10^{6}$ & 48.260  &  0.624&VLBI & 2 \\
J1919+0021 & 1.272 & $0.16^{+0.05}_{-0.04}$ & 10.11 & --4.70 & $2.63\times10^{6}$ & 36.506  &  --6.151 & VLBI & 2 \\
J1932+1059 & 0.227 & $2.77^{+0.07}_{-0.07}$ & 94.09 & 42.99 & $3.1\times10^{6}$ &  47.382  &  --3.885 &VLBI & 3 \\
J1937+2544 & 0.201 & $0.318^{+0.031}_{-0.029}$ & --10.04 & --13.06 & $4.95\times10^{6}$ & 60.836  &  2.270 & VLBI & 2 \\
J2006$-$0807 & 0.581 & $0.424^{+0.01}_{-0.01}$ & --6.19 & --10.59 & $2.02\times10^{8}$ & 34.101  &  --20.304 &VLBI & 2 \\
J2018+2839 & 0.558 & $1.03^{+0.1}_{-0.1}$ & --2.60 & --6.20 & $5.97\times10^{7}$ & 
68.099  &  --3.983&VLBI & 7 \\
J2022+2854 & 0.343 & $0.37^{+0.12}_{-0.12}$ & --4.40 & --23.60 & $2.87\times10^{6}$ & 
68.863  &  --4.671&VLBI & 7 \\
J2022+5154 & 0.529 & $0.5^{+0.07}_{-0.07}$ & --5.23 & 11.50 & $2.74\times10^{6}$ & 
87.862  &  8.380 &VLBI & 7 \\
J2046+1540 & 1.138 & $0.31^{+0.08}_{-0.08}$ & --10.48 & 0.66 & $9.88\times10^{7}$ & 61.112  &  --16.838 & VLBI & 2 \\
J2046$-$0421 & 1.547 & $0.167^{+0.026}_{-0.042}$ & 10.76 & --4.30 & $1.67\times10^{7}$ & 42.678  &  --27.387 &VLBI & 2 \\
J2055+3630 & 0.221 & $0.17^{+0.03}_{-0.03}$ & 1.04 & --2.46 & $9.51\times10^{6}$ & 79.133  &  --5.589 & VLBI & 1 \\
J2113+2754 & 1.203 & $0.704^{+0.023}_{-0.022}$ & --27.96 & --54.46 & $7.27\times10^{6}$ & 74.993  &  --14.025 &VLBI & 2 \\
J2113+4644 & 1.015 & $0.45^{+0.08}_{-0.07}$ & 9.50 & 8.84 & $2.25\times10^{7}$ & 
89.003  &  --1.266 &VLBI & 2 \\
J2144$-$3933 & 8.51 & $6.05^{+0.56}_{-0.56}$ & --57.90 & --155.90 & $2.72\times10^{8}$ & 2.794  &   --49.466 &VLBI & 13 \\
J2149+6329 & 0.38 & $0.36^{+0.07}_{-0.06}$ & 15.81 & 11.16 & $3.58\times10^{7}$ & 104.255  & 7.412&VLBI & 2 \\
J2157+4017 & 1.525 & $0.28^{+0.06}_{-0.06}$ & 16.13 & 4.12 & $7.04\times10^{6}$ & 90.488  &  --11.341 &VLBI & 1 \\
J2225+6535 & 0.683 & $1.2^{+0.17}_{-0.2}$ & 147.20 & 126.50 & $1.12\times10^{6}$ & 
 108.638 &  6.846 &VLBI & 2 \\
J2248$-$0101 & 0.477 & $0.26^{+0.05}_{-0.07}$ & --10.50 & --17.49 & $1.15\times10^{7}$ & 69.256  &  --50.620&VLBI & 13 \\
J2305+3100 & 1.576 & $0.223^{+0.033}_{-0.028}$ & --3.70 & --15.63 & $8.63\times10^{6}$ & 97.721  &  --26.657   &VLBI & 2 \\
J2313+4253 & 0.349 & $0.93^{+0.06}_{-0.07}$ & 24.15 & 5.95 & $4.93\times10^{7}$ & 104.410  & --16.422&VLBI & 1 \\
J2317+2149 & 1.445 & $0.51^{+0.06}_{-0.05}$ &8.49 & 0.19 & $2.19\times10^{7}$ & 95.831  &  --36.075&VLBI & 2 \\
J2346$-$0609 & 1.181 & $0.275^{+0.021}_{-0.036}$ & 37.38 & --20.21 & $1.37\times10^{7}$ & 83.798  &  --64.015&VLBI & 2 \\
J2354+6155 & 0.945 & $0.41^{+0.03}_{-0.04}$ & 22.76 & 4.90 & $9.2\times10^{5}$ & 116.239  & --0.194&VLBI & 13 \\
\label{taba1}
\end{longtable}
\bibliography{kick_revised}{}
\bibliographystyle{aasjournalv7.1}

\end{document}